\documentclass[onecolumn]{IEEEtran}
\usepackage{amsthm,amsmath,amssymb,amsfonts,bm}
\usepackage{mathtools}
\usepackage[table,xcdraw]{xcolor}
\usepackage{tikz}
\usepackage{booktabs,multirow,nicematrix}
\usepackage{adjustbox}
\usepackage{longtable,rotating}
\usepackage[ruled,linesnumbered]{algorithm2e}
\usepackage[shortlabels]{enumitem}
\usepackage{float,graphicx}
\usepackage[square, comma, sort&compress, numbers]{natbib}
\usepackage[colorlinks,linkcolor=blue]{hyperref}

\newcommand{\F}{\mathbb{F}}
\newcommand{\Z}{\mathbb{Z}}

\renewcommand{\eqref}[1]{\textcolor{blue}{(\ref{#1})}}

\newcommand{\x}{\boldsymbol{x}}
\newcommand{\M}{{\mathbb{M}}}

\newcommand{\C}{{\mathcal{C}}}
\newcommand{\CL}{{\mathrm{CL}}}
\renewcommand{\c}{\boldsymbol{c}}

\renewcommand{\x}{\boldsymbol{x}}
\newcommand{\y}{\boldsymbol{y}}

\newtheorem{theorem}{Theorem}[section]
\newtheorem{lemma}[theorem]{Lemma}

\newtheorem{remark}[theorem]{Remark}

\allowdisplaybreaks
\begin{document}
	
	\title{The $e$-Galois Narrow-Sense Dually-BCH Codes with length $\frac{q^r-1}{\lambda}$}
	
	\author{Keli Pu, Zhonghao Liang, Qunying Liao
		\thanks{Corresponding author: Qunying Liao. Emails: pukeli@abtu.edu.cn;  liangzhongh0807@163.com; qunyingliao@sicnu.edu.cn.}
		 \thanks{Keli Pu is with School of Mathematics, Aba Teachers University, Wenchuan 623002, China.}\thanks{Zhonghao Liang and Qunying Liao are with College of Mathematical Sciences, Sichuan Normal University, Chengdu 610066, China.}
		\thanks{This paper is supported by National Natural Science Foundation of China (12471494,12361001) and Natural Science Foundation of Sichuan Province (2024NS-
			FSC2051).}}

	\date{\today}
	\maketitle

	\begin{abstract}
BCH codes and their dual codes are two special
subclasses of cyclic codes, which play a key role in communication
and storage systems owing to their efficient encoding and decoding algorithms. In 2022, to study the duals of BCH codes and
the lower bounds on their minimum distances, Gong et al.  introduced the concept of dually-BCH code. Up to now, there have been relatively abundant results on dually-BCH codes with Euclidean inner product and Hermitian inner product. Recently, Zhou et al. first investigated primitive narrow-sense dually-BCH codes with respect to the $e$-Galois inner product. In this paper, for the narrow-sense BCH code $\C_{(q,n,\delta,1)}$ with any length, we first give a necessary and sufficient condition for $\C_{(q,n,\delta,1)}$ to be an $e$-Galois dually-BCH code in terms of the defining set, and establish another necessary and sufficient condition characterizing when $\C_{(q,n,\delta,1)}$ fails to be an $e$-Galois dually-BCH code. And then, by applying these two criteria to narrow-sense dually-BCH codes $\C$ of length $\dfrac{q^r-1}{\lambda}$, where $\lambda \mid q-1$, we derive a necessary and sufficient condition for $\C$ to be an $e$-Galois dually-BCH code in terms of the designed distance, which extends the results of Zhou et al. and resolve the research problem posed by Fan, Li and Ding in 2023.
	\end{abstract}
	

\section{Introduction}\label{sec-intro}

Let $\F_q$ be the finite field with $q=p^m$ elements, where
$p$ is a prime and $m$ is a positive integer, and let
$\F_q^*=\F_q\setminus\{0\}$. An $[n,k,d]$ linear code $\C$
over $\F_q$ is a $k$-dimensional subspace of $\F_q^n$ with
length $n$ and minimum Hamming distance $d$.
Owing to their rich algebraic structures and wide applications,
linear codes have been extensively studied over the past
several decades. Among various classes of linear codes,
cyclic codes are of particular interest due to their simple
algebraic descriptions and efficient encoding algorithms.

A linear code $\C$ of length $n$ over $\F_q$ is called a
cyclic code if $(c_{n-1},c_0,\ldots,c_{n-2})\in\C$ for
every $\c=(c_0,c_1,\ldots,c_{n-1})\in\C$.
Since each vector $\c=(c_0,c_1,\ldots,c_{n-1})\in\F_q^n$
can be identified with the polynomial
\[
c(x)=c_0+c_1x+\cdots+c_{n-1}x^{n-1}
\]
in the quotient ring $\F_q[x]/\langle x^n-1\rangle$, a linear code $\C$ of length
$n$ over $\F_q$ is cyclic if and only if it corresponds
to an ideal of $\F_q[x]/\langle x^n-1\rangle$.
Since every ideal of $\F_q[x]/\langle x^n-1\rangle$ is
principal, there exists a unique monic divisor $g(x)$ of
$x^n-1$ such that $\C=\langle g(x)\rangle$.
The polynomials $g(x)$ and $h(x)=\frac{x^n-1}{g(x)}$
are called the generator polynomial and the check polynomial
of $\C$, respectively.
Throughout this paper, we assume that $\gcd(n,q)=1$.
Let $r=\operatorname{ord}_n(q)$ and
$\F_{q^r}^*=\langle\alpha\rangle$.
Then $\beta=\alpha^{\frac{q^r-1}{n}}$ is a primitive
$n$-th root of unity.
The set
\[
T=\{i\in\Z_n:g(\beta^i)=0\}
\]
is called the defining set of $\C$ with respect to $\beta$,
where $\Z_n=\{0,1,\ldots,n-1\}$.
For more details on cyclic codes, the reader is referred
to \cite{W}.

Bose--Chaudhuri--Hocquenghem (BCH) codes are an important
class of cyclic codes and were independently introduced by
Hocquenghem in 1959 \cite{Hocquenghem1959} and by Bose and
Ray-Chaudhuri in 1960 \cite{Bose1960}.
For an integer $b$ and an integer $\delta$ with
$2\leq\delta\leq n$, define
\[
g_{(q,n,\delta,b)}(x)
=\operatorname{lcm}\left(
\M_{\beta^b}(x),\M_{\beta^{b+1}}(x),\ldots,
\M_{\beta^{b+\delta-2}}(x)
\right),
\]
where $\M_{\beta^i}(x)$ denotes the minimal polynomial of
$\beta^i$ over $\F_q$ and $\operatorname{lcm}$ denotes the
least common multiple of these polynomials.
The cyclic code of length $n$ over $\F_q$ with generator
polynomial $g_{(q,n,\delta,b)}(x)$ is called a BCH code
with designed distance $\delta$ with respect to $\beta$
and is denoted by $\C_{(q,n,\delta,b)}$.
By the BCH bound, the minimum distance of
$\C_{(q,n,\delta,b)}$ is at least $\delta$.
In particular, $\C_{(q,n,\delta,b)}$ is called a
narrow-sense BCH code if $b=1$, a primitive BCH code if
$n=q^r-1$, and a projective BCH code if
$n=\frac{q^r-1}{q-1}$. Owing to their good error-correcting capabilities and
wide applications in communication and data storage
systems, BCH codes have been extensively studied in
the literature, particularly in terms of their
algebraic structures
\cite{LiuDMTT2022TIT,WuDLS2026DCC,ZhuSWH2022TIT,Ding2015},
parameters
\cite{ChenCDL2026TIT,LiuHW2026FFABCH,GanLQS2024DCC,
	LuWS2025FFA,RenYZZ2026TIT,ShanyB2025TIT,Sun2026DCC,
	SunLD2024TIT,TiwariK2026TIT,XuWLC2025TIT,XuWLC2026TIT,
	ZhengSH2025TIT,ZhengSH2026TIT},
self-orthogonality \cite{DongLQ2026TIT},
dual containment \cite{XieCLM2025TIT},
relative hulls \cite{GanLM2026TIT},
generalized covering radii
\cite{OzbudakO2026FFA,XiongY2026TIT,YohananovS2025FFA}
and decoding algorithms
\cite{BossertSB2022TIT,ShanyB2023TIT,YangZLCZT2025TIT}.

Since a linear code $\C$ is a subspace of $\F_q^n$,
it is natural to consider its orthogonal complement
with respect to a given inner product on $\F_q^n$.
Let $\langle\cdot,\cdot\rangle$ be a nondegenerate
bilinear or sesquilinear form on $\F_q^n$.
The orthogonal complement of $\C$ with respect to
$\langle\cdot,\cdot\rangle$ is called the dual code of
$\C$ and is defined as
\[
\C^\perp=\left\{\x\in\F_q^n:
\langle\x,\y\rangle=0\text{ for all }\y\in\C\right\}.
\]
Then $\C^\perp$ is an $[n,n-k]$ linear code over $\F_q$.
Dual codes play a fundamental role in coding theory,
particularly in the study of weight distributions of
linear codes \cite{MacWilliams1963} and the construction
of quantum error-correcting codes
\cite{CalderbankShor1996,Steane1996}.
Different choices of inner products give rise to different
notions of duality for linear codes.
Two classical inner products in coding theory are the
Euclidean and Hermitian inner products.
For any two vectors $\x=(x_1,\ldots,x_n)$ and
$\y=(y_1,\ldots,y_n)$ in $\F_q^n$, they are defined as
\[
\langle\x,\y\rangle_E=\sum_{i=1}^{n}x_iy_i
\quad\text{and}\quad
\langle\x,\y\rangle_H
=\sum_{i=1}^{n}x_iy_i^{p^{\frac{m}{2}}},
\]
respectively.
The corresponding dual codes are called the Euclidean
and Hermitian dual codes of $\C$, respectively.
To date, the algebraic structures and parameters of
the duals of BCH codes have been extensively studied
with respect to the Euclidean inner product
\cite{AugotL1996TIT,DingT2020TIT,Ferard2003FFA,
	GanLMXZ2025TIT,GengYZZ2022FFA,GongDL2022TIT,
	LiCHZ2026JAMC,LianZ2025AMC,MorenoPP1998TIT,
	QiangWH2025FFA,Voloch2001TIT,WangWLW2024TIT,
	WangXZ2024TIT,XuWLC2026FFA,Yan2026FFA,
	ZhangLX2023DM,ZhuLZ2024DM}
and the Hermitian inner product
\cite{FanLD2023TIT,WangLWZL2025arXiv,YuLP2026CAM}.

Although the dual of a cyclic code is always cyclic,
the dual of a BCH code is not necessarily a BCH code
with respect to the same primitive $n$-th root of unity.
This naturally raises the question of when a BCH code
retains its BCH structure under duality.
To address this question, Gong, Ding and Li
\cite{GongDL2022TIT} introduced the concept of dually-BCH
codes in 2022.
Specifically, a BCH code $\C_{(q,n,\delta,b)}$ with
respect to $\beta$ is called a dually-BCH code if its
Euclidean dual is also a BCH code with respect to $\beta$. At the same time, they established
necessary and sufficient conditions in terms of the
designed distance $\delta$ for primitive narrow-sense
BCH codes and projective narrow-sense ternary BCH codes
to be dually-BCH codes and derived lower bounds on the
minimum distances of their duals.
In 2023, Fan, Li and Ding \cite{FanLD2023TIT} extended
the concept of dually-BCH codes to the Hermitian inner
product and characterized the Hermitian dually-BCH
property of primitive narrow-sense BCH codes over
finite fields of square order and projective narrow-sense
BCH codes over $\F_4$.
Since then, dually-BCH codes have been extensively studied,
and the corresponding results are summarized in
Table~\ref{tab:dually-BCH}.

In 2017, Fan and Zhang \cite{Fan2017} introduced the
$e$-Galois inner product as a generalization of both
the Euclidean and Hermitian inner products.
For an integer $e$ with $0\leq e\leq m-1$, the $e$-Galois
inner product of $\x$ and $\y$ is defined as
\[
\langle\x,\y\rangle_e=\sum_{i=1}^{n}x_iy_i^{p^e}.
\]
It reduces to the Euclidean inner product when $e=0$
and to the Hermitian inner product when $m$ is even
and $e=\frac{m}{2}$.
The corresponding dual code of $\C$ is called the
$e$-Galois dual code of $\C$ and is denoted by
$\C^{\perp_e}$.
It is well known that the $e$-Galois dual of a cyclic
code is also cyclic.
More precisely, let $T$ and $S$ be the defining sets
of a cyclic code $\C$ and its $e$-Galois dual
$\C^{\perp_e}$ with respect to $\beta$, respectively.
Then
\[
S=\Z_n\setminus T^{-p^e},
\]
where $T^{-p^e}=\{-ip^e\bmod n:i\in T\}$.

It is therefore natural to investigate the dually-BCH
property of BCH codes with respect to the $e$-Galois
inner product.
Specifically, a BCH code $\C_{(q,n,\delta,b)}$ with
respect to $\beta$ is called an $e$-Galois dually-BCH
code if its $e$-Galois dual is also a BCH code with
respect to $\beta$.
To the best of our knowledge, Zhou et al.
\cite{ZhouHH2026Galois} were the first to investigate
$e$-Galois dually-BCH codes.
They established a necessary and sufficient condition
in terms of the designed distance $\delta$ for primitive
narrow-sense BCH codes to be $e$-Galois dually-BCH codes.
However, little is known about the $e$-Galois dually-BCH
property of nonprimitive narrow-sense BCH codes.

In this paper, we investigate the $e$-Galois dually-BCH
property of narrow-sense BCH codes of more general lengths.
We first establish a necessary and sufficient condition
in terms of defining sets for a narrow-sense BCH code
$\C_{(q,n,\delta,1)}$ of arbitrary length $n$ coprime to
$q$ to be an $e$-Galois dually-BCH code.
We then derive a necessary and sufficient condition in
terms of $q$-cyclotomic coset leaders modulo $n$ for
$\C_{(q,n,\delta,1)}$ to fail to be an $e$-Galois
dually-BCH code.
By applying these two criteria, we obtain an explicit
necessary and sufficient condition in terms of the
designed distance $\delta$ for narrow-sense BCH codes
of length $n=\frac{q^r-1}{\lambda}$ to be $e$-Galois
dually-BCH codes, where $m\geq2$, $r\geq3$,
$1\leq e\leq m-1$ and $\lambda$ is a positive divisor
of $q-1$.
In particular, when $\lambda=1$, our result reduces
to that of Zhou et al. \cite{ZhouHH2026Galois}.
Furthermore, when $\lambda=q-1$, $m$ is even and
$e=\frac{m}{2}$, our result yields a necessary and
sufficient condition for projective narrow-sense BCH
codes to be Hermitian dually-BCH codes, thereby
answering the question raised by Fan, Li and Ding
\cite{FanLD2023TIT} in 2023 for $r\geq3$.

The remainder of this paper is organized as follows.
Section~\ref{sec2} presents some notation and preliminary
results.
Section~\ref{sec3} establishes two general criteria for
characterizing $e$-Galois dually-BCH codes.
In Section~\ref{sec4}, we apply these criteria to
characterize $e$-Galois dually-BCH codes of length
$n=\frac{q^r-1}{\lambda}$, where $\lambda\mid(q-1)$.
Finally, Section~\ref{sec5} concludes this paper.

\begin{table}[H]
	\centering
	\caption{Known results for BCH codes to be dually-BCH}
	\label{tab:dually-BCH}
	\begingroup
	\linespread{1}\selectfont
	\setlength{\tabcolsep}{4pt}
	\renewcommand{\arraystretch}{1.40}
	\resizebox{\linewidth}{!}{%
		\begin{tabular}{|c|c|c|l|l|c|c|}
			\hline
			\textbf{Inner product}&\begin{tabular}{@{}c@{}}\textbf{Code class}\\$\C_{(q,n,\delta,b)}$\end{tabular}&\textbf{Length $n$}&\multicolumn{1}{c|}{\textbf{Conditions}}&\multicolumn{1}{c|}{\textbf{Dually-BCH iff}}&\multicolumn{2}{c|}{\textbf{Reference}}\\
			\hline
			\multirow{38}{*}{Euclidean}
			&\multirow{7}{*}{$b=0$}
			&\multirow{4}{*}{$q^t+1$}
			&$2\nmid q,\ t=1$&$3\le\delta\le\Delta_1+1$&\multirow{4}{*}{\cite{FuL2024FFA}}&\\
			\cline{4-5}\cline{7-7}
			&&&$2\nmid q,\ t=2$&$\delta=3$ or $\Delta_2+1\le\delta\le\Delta_1+1$&&Theorem~4.2\\
			\cline{4-5}\cline{7-7}
			&&&$2\nmid q,\ 2\nmid t,\ t\ge3$&\multirow{2}{*}{$\Delta_2+2\le\delta\le\Delta_1+1$}&&\multirow{2}{*}{Theorem~4.3}\\
			\cline{4-4}
			&&&$2\nmid q,\ t\equiv2\pmod4,\ t\ge6$&&&\\
			\cline{3-7}
			&&\multirow{2}{*}{$\frac{q^t+1}{2}$}
			&$q=3,\ 2\nmid t,\ t\ge3$&$\delta=3$ or $\Delta_2+1\le\delta\le\Delta_1+1$&\multirow{2}{*}{\cite{LiCHZ2026JAMC}}&Theorem~4.2\\
			\cline{4-5}\cline{7-7}
			&&&$q>3,\ q\equiv3\pmod4,\ 2\nmid t,\ t\ge3$&$\Delta_2+2\le\delta\le\Delta_1+1$&&Theorem~4.4\\
			\cline{3-7}
			&&$\lambda(q^t+1)$&$\lambda\ge2,\ \lambda\mid(q-1),\ 2\nmid t,\ t\ge3$&$\Delta_2+2\le\delta\le\Delta_1+1$&\cite{LiuWZ2027FFA}&Theorem~4.9\\
			\cline{2-7}
			&\multirow{13}{*}{$b=1$}&\multirow{2}{*}{$q^r-1$}
			&$q=2,\ r\ge6$&$\delta\in\{2,3\}$ or $\Delta_2<\delta\le n$&\multirow{3}{*}{\cite{GongDL2022TIT}}&Theorem~17\\
			\cline{4-5}\cline{7-7}
			&&&$q\ge3,\ r\ge2$&$\delta=2$ or $\Delta_2<\delta\le n$&&Theorem~22\\
			\cline{3-5}\cline{7-7}
			&&\multirow{2}{*}{$\frac{q^r-1}{q-1}$}
			&$q=3,\ r\ge4$&$\Delta_1<\delta\le n$&&Theorem~30\\
			\cline{4-7}
			&&&$q\ge3,\ r\ge4$&$\Delta_1<\delta\le n$&\multirow{4}{*}{\cite{WangWLW2024TIT}}&Theorem~33\\
			\cline{3-5}\cline{7-7}
			&&\multirow{3}{*}{$\frac{q^r-1}{q+1}$}
			&$q=2,\ 2\mid r,\ r\ge4$&$\Delta_1<\delta\le n$&&Theorem~19\\
			\cline{4-5}\cline{7-7}
			&&&$q\ge3,\ r=4$&$\delta=2$ or $\Delta_1\le\delta\le n$&&\multirow{2}{*}{Theorem~20}\\
			\cline{4-5}
			&&&$q\ge3,\ 2\mid r,\ r\ge6$&$\Delta_1<\delta\le n$&&\\
			\cline{3-7}
			&&\multirow{3}{*}{$\frac{q^t-1}{q^s-1}$}
			&$q=2,\ s=1,\ t\ge6$&$\delta\in\{2,3\}$ or $\Delta_2<\delta\le n$&\multirow{5}{*}{\cite{WangXZ2024TIT}}&\multirow{3}{*}{Theorem~3}\\
			\cline{4-5}
			&&&$q=2,\ s\ge2,\ s\mid t,\ \frac{t}{s}\ge3,\ t\ge6$&$\Delta_1<\delta\le n$&&\\
			\cline{4-5}
			&&&$q\ge3,\ s\ge1,\ s\mid t,\ \frac{t}{s}\ge3,\ t\ge4$&$\Delta_1<\delta\le n$&&\\
			\cline{3-5}\cline{7-7}
			&&\multirow{2}{*}{$\frac{q^t-1}{\lambda}$}
			&$q\ge3,\ \lambda=1,\ t\ge2$&$\delta=2$ or $\Delta_2<\delta\le n$&&\multirow{2}{*}{Theorem~4}\\
			\cline{4-5}
			&&&$1<\lambda<q-1,\ \lambda\mid(q-1),\ t\ge2$&$\Delta_1<\delta\le n$&&\\
			\cline{2-7}
			&\multirow{12}{*}{\shortstack{Negacyclic\\$b=1$}}&\multirow{3}{*}{$q^t-1$}
			&$q=3,\ t\ge5$&$\delta\in\{2,3\}$ or $h_2\le\delta<h_1$&\multirow{3}{*}{\cite{YuK2025CC}}&Theorem~5\\
			\cline{4-5}\cline{7-7}
			&&&$q=5,\ t\ge5$&$\delta=2$ or $h_2\le\delta<h_1$&&Theorem~6\\
			\cline{4-5}\cline{7-7}
			&&&$2\nmid q,\ q\ge7,\ t\ge4$&$\delta=2$ or $h_2\le\delta<h_1$&&Theorem~4\\
			\cline{3-7}
			&&\multirow{2}{*}{$\frac{q^t-1}{2}$}
			&$q=3,\ t\ge3$&$\delta\in\{2,3\}$ or $h_2\le\delta\le n$&\multirow{2}{*}{\cite{PangYZK2026DM}}&Theorem~4.3\\
			\cline{4-5}\cline{7-7}
			&&&$2\nmid q,\ q>3,\ t\ge3$&$\delta=2$ or $h_2\le\delta\le n$&&Theorem~5.3\\
			\cline{3-7}
			&&\multirow{5}{*}{$\frac{q^t+1}{2}$}
			&$q=3,\ 2\nmid t,\ t\ge3$&$\delta\in\{2,3\}$ or $h_2\le\delta<h_1$&\multirow{5}{*}{\cite{FuL2025DM}}&Theorem~3.2\\
			\cline{4-5}\cline{7-7}
			&&&$q=3,\ 2\mid t,\ t>2$&$h_3\le\delta<h_1$&&Theorem~3.4\\
			\cline{4-5}\cline{7-7}
			&&&$q>3,\ q\equiv3\pmod4,\ 2\nmid t,\ t\ge3$&$h_2\le\delta<h_1$&&Theorem~3.6\\
			\cline{4-5}\cline{7-7}
			&&&$q>3,\ q\equiv3\pmod4,\ t=2$&$\delta=2$ or $h_2\le\delta<h_1$&&Theorem~3.8\\
			\cline{4-5}\cline{7-7}
			&&&$q>3,\ q\equiv3\pmod4,\ 2\mid t,\ t>2$&$h_2\le\delta<h_1$&&Theorem~3.9\\
			\cline{3-7}
			&&\multirow{2}{*}{$\frac{q^t-1}{2(q-1)}$}
			&$q=3,\ 2\mid t,\ t\ge6$&$h_1\le\delta\le n$&\multirow{2}{*}{\cite{PangLY2026JAMC}}&Theorem~16\\
			\cline{4-5}\cline{7-7}
			&&&$2\nmid q,\ q>3,\ 2\mid t,\ t\ge4$&$h_1\le\delta\le n$&&Theorem~18\\
			\cline{2-7}
			&\multirow{6}{*}{$b=2$}&\multirow{2}{*}{$q^r-1$}
			&$q=2,\ r\ge6$&$\delta=2$ or $\Delta_2\le\delta\le n-1$&\multirow{6}{*}{\cite{ZhangLX2023DM}}&Theorem~13\\
			\cline{4-5}\cline{7-7}
			&&&$q\ge3,\ r\ge2$&$\Delta_2\le\delta\le n-1$&&Theorem~12\\
			\cline{3-5}\cline{7-7}
			&&$\frac{q^r-1}{q-1}$&$q\ge3,\ r\ge4$&$\Delta_1\le\delta\le n-1$&&Theorem~35\\
			\cline{3-5}\cline{7-7}
			&&\multirow{3}{*}{$\frac{q^{2s}-1}{q+1}$}
			&$q=2,\ 2\mid s,\ s\ge2$&$\Delta_1\le\delta\le n-1$&&Theorem~28\\
			\cline{4-5}\cline{7-7}
			&&&$q\ge3,\ s=2$&$\Delta_1-1\le\delta\le n-1$&&\multirow{2}{*}{Theorem~27}\\
			\cline{4-5}
			&&&$q\ge3,\ s>2$&$\Delta_1\le\delta\le n-1$&&\\
			\hline
			\multirow{4}{*}{Hermitian}&\multirow{4}{*}{$b=1$}&$q^r-1$&$2\mid m,\ r\ge3$&$(q-1)q^{r-1}\le\delta\le n$&\multirow{2}{*}{\cite{FanLD2023TIT}}&Theorem~6\\
			\cline{3-5}\cline{7-7}
			&&$\frac{q^r-1}{q-1}$&$q=4,\ r\ge4$&$\Delta_1<\delta\le n$&&Theorem~15\\
			\cline{3-7}
			&&$\frac{q^r-1}{q+1}$
			&$2\mid m,\ 2\mid r,\ r\ge4$
			&$\Delta_1<\delta\le n$
			&\cite{YuLP2026CAM}&Theorem~18\\
			\hline
			\multirow{2}{*}{Galois}&\multirow{2}{*}{$b=1$}
			&$q^r-1$&$1\le e\le m-1,\ r\ge3$&$(q-1)q^{r-1}\le\delta\le n$&\cite{ZhouHH2026Galois}&Theorem~1\\
			\cline{3-7}
			&&$\frac{q^r-1}{\lambda}$&$1\le e\le m-1,\ \lambda\mid(q-1),\ r\ge3$&$\Delta_1<\delta\le n$&\multicolumn{2}{c|}{Theorem~\ref{main-theorem}}\\
			\hline
	\end{tabular}}
	\par\smallskip
	\begin{minipage}{\linewidth}
		\footnotesize
		\textit{Note.} $q=p^m$ and $r=\operatorname{ord}_n(q)$. The positive integers $s$ and $t$ are local to each row.
		$\Delta_i$ denotes the $i$-th largest $q$-cyclotomic coset leader modulo $n$.
		For negacyclic BCH codes, $h_i=\frac{\phi_i+3}{2}$, where $\phi_i$ denotes the $i$-th largest odd $q$-cyclotomic coset leader modulo $2n$.
	\end{minipage}
	\endgroup
\end{table}

\section{Preliminaries}\label{sec2}
 In this section, we present two properties of the $q$-cyclotomic coset leader modulo $n$
  and recall a know result.  Starting from now on, we adopt the following notions unless otherwise stated.

\begin{itemize}
	\item $q$ is an prime power and $\F_q$  is the finite field with $q$ elements.
	\item $n$ is a positive integer  coprime to $q$.
    \item $\C_{(q,n,\delta,1)}$ denotes the narrow-sense BCH code of length $n$ over $\F_q$ with designed distance $\delta$, $\C_{(q,n,\delta,1)}^{\perp_e}$ denotes  the $e$-Galois dual code of $\C_{(q,n,\delta,1)}$.
	\item  For any $s\in\Z_n$, the $q$-cyclotomic coset of $s$ modulo $n$ is defined by
	$$
	C_s=\{s,sq,sq^2,\ldots,sq^{l_s-1}\}_{\bmod n}\subseteq\Z_n,
	$$
	where $l_s$ is the smallest positive integer such that
	\[
	s\equiv sq^{l_s}\pmod n.
	\]
	The smallest integer in $C_s$ is called the coset leader of $C_s$
	and is denoted by $\CL_n(s)=\min C_s$. More generally, for any
	positive integer $M$ with $\gcd(M,q)=1$, let $\CL_M(s)$ denote
	the leader of the $q$-cyclotomic coset of $s$ modulo $M$.
	\item $\lceil x\rceil $ denotes the smallest integer greater than or equal to $x$.
\end{itemize}
	
The following lemma establishes an equivalence among three
conditions involving the two defining sets and the
$q$-cyclotomic coset leader.
	\begin{lemma}\label{lem:coset-leader}
		Let $T$ and $S$ be the defining sets of
		$\C_{(q,n,\delta,1)}$ and
		$\C_{(q,n,\delta,1)}^{\perp_e}$ with respect to $\beta$,
		respectively. Then, for any
		$x\in\Z_n\setminus\{0\}$, we have
		\[
		-p^e x\in S
		\Longleftrightarrow
		x\notin T
		\Longleftrightarrow
		\CL_{n}(x)\geq\delta.
		\]
	\end{lemma}
	
	\begin{proof}
		By $\gcd(p^e,n)=1$ and the definition of $T^{-p^e}$, we have
		\[
		\begin{aligned}
			-p^e x\in T^{-p^e}
			&\Longleftrightarrow \exists\ i\in T\ \text{such that}\ -p^e x\equiv -p^e i\pmod n
			\\
			&\Longleftrightarrow \exists\ i\in T\ \text{such that}\ x\equiv i\pmod n\\
			&\Longleftrightarrow x\in T.
		\end{aligned}
		\]
		Since $S=\Z_n\setminus T^{-p^e}$, it follows that
		\[
		-p^e x\in S\Longleftrightarrow x\notin T.
		\]
		
		On the other hand, since
		$T=\bigcup\limits_{i=1}^{\delta-1}C_i$ and any two distinct
		$q$-cyclotomic cosets modulo $n$ are disjoint, we have
		\[
		\begin{aligned}
			x\in T
			&\Longleftrightarrow \exists\ i\ \text{with}\ 1\leq i\leq\delta-1\ \text{such that}\ x\in C_i\\
			&\Longleftrightarrow \exists\ i\ \text{with}\ 1\leq i\leq\delta-1\ \text{such that}\ C_x=C_i\\
			&\Longleftrightarrow
			C_x\cap\{1,2,\ldots,\delta-1\}\neq\emptyset\\
			&\Longleftrightarrow
			1\leq\operatorname{CL}_{n}(x)\leq\delta-1,
		\end{aligned}
		\]
		where the last equivalence follows from $x\neq0$.
		Consequently,
		\[
		x\notin T
		\Longleftrightarrow
		\operatorname{CL}_{n}(x)\geq\delta.
		\]
		This completes the proof.
	\end{proof}
\begin{remark}\label{remarkIJ}
	Since $0\notin T$ and $1\in T$, we have $0\in S$ and $-p^e\notin S$.
	Thus the following minima are well defined,
	$$I=\min\{i\ge 1 \mid i\notin S\},\qquad
	J=\min\{i\ge 1 \mid -i\notin S\}.$$
\end{remark}

In particular, for $n=\frac{q^r-1}{\lambda}$, we have the following two properties of the $q$-cyclotomic coset leader modulo $n$.	

\begin{lemma}\label{lem:largest-leader}
	\rm(\cite[Proposition 3.1]{LiuHW2026FFABCH})
	Let $q\geq2$ be a prime power, $r\geq1$ be an integer
	and $\lambda$ be a positive divisor of $q-1$.
	Then the largest $q$-cyclotomic coset leader modulo
	$n=\frac{q^r-1}{\lambda}$ is
	\[
	\Delta=
	\frac{q^r-\displaystyle\sum_{t=1}^{\lambda}
		q^{\left\lceil\frac{rt}{\lambda}\right\rceil-1}-1}
	{\lambda}.
	\]
\end{lemma}

The following lemma establishes a relationship between
$q$-cyclotomic coset leaders modulo $\frac{q^r-1}{\lambda}$
and modulo $q^r-1$.
	\begin{lemma}\label{lem:lift}
		Let $n=\frac{q^r-1}{\lambda}$, where $\lambda$ is
		a positive divisor of $q^r-1$.
		For any integer $z$ with $1\leq z<n$, the following
		statements hold.
		
		$(1)$\ $\lambda\CL_n(z)=\CL_{q^r-1}(\lambda z).$
		
		$(2)$ $\lambda\CL_n(-z)
		=q^r-1-\max\limits_{0\leq j\leq r-1}
		\{\lambda zq^j\bmod(q^r-1)\}.$
	\end{lemma}	
	\begin{proof}
		$(1)$ For any non-negative integer $j$, there exist integers $u_j$ and $v_j$
		such that
		\[
		zq^j=u_jn+v_j,\qquad 0\leq v_j<n.
		\]
		Multiplying both sides by $\lambda$, we obtain
		\[
		\lambda zq^j=u_j(q^r-1)+\lambda v_j.
		\]
		Since $0\leq v_j<n$ and $0\leq\lambda v_j<q^r-1$, we have
		\[
		\lambda(zq^j\bmod n)
		=\lambda v_j
		=\lambda zq^j\bmod(q^r-1).
		\]
		It follows from the definition of coset leaders that
		\[
		\begin{aligned}
			\lambda\CL_n(z)
			&=\lambda\min_{0\leq j\leq r-1}
			\{zq^j\bmod n\}\\
			&=\min_{0\leq j\leq r-1}
			\{\lambda(zq^j\bmod n)\}\\
			&=\min_{0\leq j\leq r-1}
			\{\lambda zq^j\bmod(q^r-1)\}\\
			&=\CL_{q^r-1}(\lambda z).
		\end{aligned}
		\]
		This completes the proof.
		
		(2) Since $1\leq z<n$, we have
		\[
		0<\lambda z<\lambda n=q^r-1.
		\]
		Together with $\gcd(q,q^r-1)=1$, this implies that
		$q^r-1\nmid\lambda zq^j$ for any $0\leq j\leq r-1$. Then there exist integers
		$u_j$ and $v_j$ such that
		\[
		\lambda zq^j=u_j(q^r-1)+v_j,
		\qquad 0<v_j<q^r-1.
		\]
		It follows that
		\[
		-\lambda zq^j=(-u_j-1)(q^r-1)+(q^r-1-v_j).
		\]
		Since $0<q^r-1-v_j<q^r-1$, we obtain
		$$(-\lambda zq^j)\bmod(q^r-1) =q^r-1-v_j =q^r-1-\big(\lambda zq^j\bmod(q^r-1)\big).$$
		Note that $1\leq n-z<n$ and $-z\equiv n-z\pmod n$.
		It follows from $(1)$ that
		\[
		\begin{aligned}
			\lambda\CL_n(-z)
			&=\lambda\CL_n(n-z)\\
			&=\CL_{q^r-1}(\lambda(n-z))\\
			&=\CL_{q^r-1}(q^r-1-\lambda z)\\
			&=\CL_{q^r-1}(-\lambda z)\\
			&=\min_{0\leq j\leq r-1}
			\{(-\lambda zq^j)\bmod(q^r-1)\}\\
			&=\min_{0\leq j\leq r-1}
			\{q^r-1-(\lambda zq^j\bmod(q^r-1))\}\\
			&=q^r-1-\max_{0\leq j\leq r-1}
			\{\lambda zq^j\bmod(q^r-1)\}.
		\end{aligned}
		\]
		
		This completes the proof.
	\end{proof}

\section{Two Necessary and Sufficient Conditions for $e$-Galois Dually-BCH Codes}\label{sec3}
In this section,  for any code length $n$ with $\gcd(n,q)=1$,  we provide a necessary and sufficient
	condition for the narrow-sense BCH code
	$\C_{(q,n,\delta,1)}$ to be an $e$-Galois dually-BCH code
	in terms of the defining set of its $e$-Galois dual. Furthermore, we derive the following necessary and sufficient condition under which the narrow-sense BCH code $\C_{(q,n,\delta,1)}$ is not an $e$-Galois dually-BCH code with respect to $\beta$.
	
	\begin{theorem}\label{dually-BCHS}
		Let $T$ and $S$ be the defining sets of
		$\C_{(q,n,\delta,1)}$ and
		$\C_{(q,n,\delta,1)}^{\perp_e}$ with respect to $\beta$,
		respectively.
		Denote
		\[
		I=\min\{i\geq 1:i\bmod n\notin S\}
		\quad\text{and}\quad
		J=\min\{i\geq 1:-i\bmod n\notin S\}.
		\]
		Then the narrow-sense BCH code
		$\C_{(q,n,\delta,1)}$ is an $e$-Galois dually-BCH code
		with respect to $\beta$ if and only if
		\[
		S=\bigcup_{i=1-J}^{I-1}C_i.
		\]
	\end{theorem}
	
	\begin{proof}
		By Remark~\ref{remarkIJ}, $I$ and $J$ are well defined. By their minimality, we have
		$$1,2,\ldots,I-1\in S$$
		and
		$$
		-1,-2,\ldots,-(J-1)\in S.
		$$
		Since $0\in S$ and $S$ is a union of $q$-cyclotomic cosets, we obtain
		$$
		\bigcup_{i=1-J}^{I-1}C_i\subseteq S.
		$$
		
		$(\Longrightarrow)$ Suppose that $\C_{(q,n,\delta,1)}$ is an $e$-Galois
		dually-BCH code with respect to $\beta$.
		Then there exist integers $b$ and $d$ with $2\leq d\leq n$
		such that
		$$\C_{(q,n,\delta,1)}^{\perp_e}
		=\C_{(q,n,d,b)},$$
		i.e.,
		\[
		S=\bigcup_{i=b}^{b+d-2}C_i.
		\]
		Since $0\in S$ and $C_0=\{0\}$, there exists some $i$ with $b\leq i\leq b+d-2$ such that
		$0\in C_{i}$. By $\gcd(n,q)=1$ and the definition of $q$-cyclotomic cosets modulo $n$, we know that there exist some non-negative integer $s$ such that
		$$
		iq^s\equiv0\pmod n\Longleftrightarrow i\equiv0\pmod n,$$
		thus, there exists some integer $t$ such that
		$$b\leq tn\leq b+d-2.$$ By the definition of $q$-cyclotomic cosets modulo $n$, for any integer $t$ and $i$, we have
		$$C_i=C_{i-tn},$$
		then
		$$
		\bigcup_{i=b}^{b+d-2}C_i
		=
		\bigcup_{i=b-tn}^{b+d-2-tn}C_i.
		$$
		By $b\leq tn\leq b+d-2,$ we have
		$$
		b-tn\leq0\leq b+d-2-tn.
		$$
		Let $b^{(1)}=b-tn$. Then
		$$S=\bigcup_{i=b^{(1)}}^{b^{(1)}+d-2}C_i.
		$$
		Next, we prove the following inequality chain
		$$
		1-J\leq b^{(1)}\leq 0\leq b^{(1)}+d-2\leq I-1.
		$$
		
		For $1-J\leq b^{(1)}$, if $b^{(1)}\leq -J$, then by $J\geq 1$,  we have
		$$b^{(1)}\leq-J<0\leq b^{(1)}+d-2,$$
		it means $-J\pmod n\in S$, which contradicts the definition of $J$.
		
		For $b^{(1)}+d-2\leq I-1$, if $b^{(1)}+d-2\geq I$, then by $I\geq 1$,  we have
		$$b^{(1)}\leq 0<I\leq b^{(1)}+d-2,$$
		it means $I\pmod n\in S$, which contradicts the definition of $I$.
		
		It follows that
		\[
		S=\bigcup_{i=b^{(1)}}^{b^{(1)}+d-2}C_i
		\subseteq\bigcup_{i=1-J}^{I-1}C_i
		\subseteq S.
		\]
		Thus,
		\[
		S=\bigcup_{i=1-J}^{I-1}C_i.
		\]
		
		$(\Longleftarrow)$ Suppose that
		\[
		S=\bigcup_{i=1-J}^{I-1}C_i.
		\]
		By $0\in S$ and $I\notin S$, we have
		$$1\leq I\leq n-1,$$
		then $n-I\geq 1$. Note that $-(n-I)\equiv I\pmod n$, by $I\notin S$, we have
		$-(n-I)\notin S$, it means
		$$n-I\in\{j\geq1:-j\bmod n\notin S\}.$$
		Thus, the definition of $J$ implies that $J\leq n-I$.
		Hence, $2\leq I+J\leq n$.
		It follows from
		\[
		S=\bigcup_{i=1-J}^{(1-J)+(I+J)-2}C_i
		\]
		and the definition of BCH codes that
		\[
		\C_{(q,n,\delta,1)}^{\perp_e}
		=\C_{(q,n,I+J,1-J)}.
		\]
		Therefore, $\C_{(q,n,\delta,1)}$ is an $e$-Galois
		dually-BCH code with respect to $\beta$.
		
		This completes the proof.
	\end{proof}
	
	Based on Theorem~\ref{dually-BCHS}, we derive the following
	necessary and sufficient condition for the
	narrow-sense BCH code $\C_{(q,n,\delta,1)}$ to fail to be
	an $e$-Galois dually-BCH code with respect to $\beta$.
	
	\begin{theorem}\label{non-dually-BCH}
		Let $S$ be the defining set of
		$\C_{(q,n,\delta,1)}^{\perp_e}$ with respect to $\beta$.
		Then $\C_{(q,n,\delta,1)}$ is not an $e$-Galois
		dually-BCH code with respect to $\beta$ if and only if
		there exist integers $A$ and $B$ with $1\leq A,B<n$
		and an element $z\in S$ such that
		\[
		A,-B\notin S,\qquad
		\operatorname{CL}_{n}(z)\geq A,\qquad
		\operatorname{CL}_{n}(-z)\geq B.
		\]
	\end{theorem}
	
	\begin{proof}
		Let $I$ and $J$ be defined as in
		Theorem~\ref{dually-BCHS}.
		
		$(\Longrightarrow)$ Suppose that $\C_{(q,n,\delta,1)}$ is not an
		$e$-Galois dually-BCH code with respect to $\beta$.
		By Theorem~\ref{dually-BCHS}, we have
		\[
		\bigcup_{i=1-J}^{I-1}C_i\subsetneq S.
		\]
		Hence, there exists an element
		\[
		z\in S\setminus\bigcup_{i=1-J}^{I-1}C_i.
		\]
		If $\operatorname{CL}_{n}(z)<I$, then
		\[
		z\in C_{\operatorname{CL}_{n}(z)}
		\subseteq\bigcup_{i=0}^{I-1}C_i,
		\]
		which is a contradiction. Similarly, if
		$\operatorname{CL}_{n}(-z)<J$, then
		\[
		z\in C_{-\operatorname{CL}_{n}(-z)}
		\subseteq\bigcup_{i=1-J}^{0}C_i,
		\]
		which is a contradiction. Thus,
		\[
		\operatorname{CL}_{n}(z)\geq I
		\quad\text{and}\quad
		\operatorname{CL}_{n}(-z)\geq J.
		\]
		Note that $1\leq I,J<n$ and $I,-J\notin S$, then by taking $A=I$ and $B=J$, this completes the proof.
		
		$(\Longleftarrow)$ Suppose that there exist integers $A$ and
		$B$ with $1\leq A,B<n$ and an element $z\in S$
		such that
		$$A,-B\notin S,\qquad
		\operatorname{CL}_{n}(z)\geq A,\qquad
		\operatorname{CL}_{n}(-z)\geq B.$$
		By the definitions of $I$ and $J$, we have
		$I\leq A$ and $J\leq B$. It follows that
		\[
		\operatorname{CL}_{n}(z)\geq A\geq I
		\quad\text{and}\quad
		\operatorname{CL}_{n}(-z)\geq B\geq J.
		\]
		Hence,
		\[
		z\notin\bigcup_{i=0}^{I-1}C_i
		\quad\text{and}\quad
		-z\notin\bigcup_{i=0}^{J-1}C_i.
		\]
		Since $C_{-i}=-C_i$, we obtain
		\[
		z\notin\bigcup_{i=1-J}^{I-1}C_i.
		\]
		Note that $z\in S$, we have
		\[
		\bigcup_{i=1-J}^{I-1}C_i\subsetneq S.
		\]
		Therefore, by Theorem~\ref{dually-BCHS},
		$\C_{(q,n,\delta,1)}$ is not an $e$-Galois
		dually-BCH code with respect to $\beta$.
	\end{proof}
	\section{The $e$-Galois dually-BCH code with length $\frac{q^r-1}{\lambda}$}\label{sec4}

In this section, let $q=p^m$, $1\leq e\leq m-1$, $n=\frac{q^r-1}{\lambda}$, where $m\geq 2$, $r\geq 3$  and
	$\lambda$ is a positive divisor of $q-1$. By giving upper bounds for $I$ and $J$ in Theorem~\ref{dually-BCHS}, and proving the existence of elements satisfying certain coset leader conditions, we give a sufficient and necessary condition in terms of the designed distances
to ensure that the narrow-sense BCH code $\C_{(q,n,\delta,1)}$ is an $e$-Galois dually-BCH code.
\begin{theorem}\label{main-theorem}
	For any integer $e$ with $1\leq e\leq m-1$,
	the narrow-sense BCH code $\C_{(q,n,\delta,1)}$
	is an $e$-Galois dually-BCH code with respect to
	$\beta$ if and only if
	\[
	D(q,r,\lambda)\leq\delta\leq n,
	\]
	where
	\[
	D(q,r,\lambda)=
	\frac{q^r-\displaystyle\sum_{t=1}^{\lambda}
		q^{\left\lceil\frac{rt}{\lambda}\right\rceil-1}
		-1}{\lambda}+1.
	\]
\end{theorem}
\begin{remark}
	(1) By taking $\lambda=1$ in Theorem~\ref{main-theorem}, we have $n=q^r-1$ and
	\[
	D(q,r,1)=q^r-q^{r-1}=(q-1)q^{r-1}.
	\]
	It follows from Theorem~\ref{main-theorem} that
	the primitive narrow-sense BCH code $\C_{(q,n,\delta,1)}$
	is an $e$-Galois dually-BCH code if and only if
	\[
	(q-1)q^{r-1}\leq\delta\leq n,
	\]
	which coincides with \cite[Theorem~1]{ZhouHH2026Galois}.
	In particular, when $m$ is even and $e=\frac{m}{2}$,
	one can recover \cite[Theorem~6]{FanLD2023TIT}.
	
	(2) By taking $\lambda=q-1$ Theorem~\ref{main-theorem}, we have
	$n=\frac{q^r-1}{q-1}$ and
	\[
	D(q,r,q-1)
	=q^{r-1}
	-\frac{\displaystyle\sum_{t=1}^{q-2}
		q^{\left\lceil\frac{rt}{q-1}\right\rceil-1}-q+2}{q-1}.
	\]
	In particular, when $q=4$ and $e=1$, we have
	\[
	D(4,r,3)
	=4^{r-1}
	-\frac{4^{\left\lceil\frac{r}{3}\right\rceil-1}
		+4^{\left\lceil\frac{2r}{3}\right\rceil-1}-2}{3}.
	\]
	Thus, Theorem~\ref{main-theorem} reduces to
	\cite[Theorem~15]{FanLD2023TIT} for $r\geq4$.
	Moreover, when $q\geq9$, $m$ is even and
	$e=\frac{m}{2}$, Theorem~\ref{main-theorem} provides
	a necessary and sufficient condition for projective
	narrow-sense BCH codes to be Hermitian dually-BCH
	codes, thereby answering the question raised by
	Fan, Li and Ding \cite{FanLD2023TIT} for $r\geq3$.
\end{remark}
	\subsection{The upper bound of $I,J$ in
		Theorem~\ref{dually-BCHS}}
	In this subsection, for some range of $\delta$, we give the upper bound of $I,J$ in
	Theorem~\ref{dually-BCHS}.	
	\begin{lemma}\label{lem:missing-elements}
		The following three statements are true.
		
		$(1)$ For $2\leq\delta\leq n$, we have $J\leq p^e$.
		
		$(2)$ If $\delta>\frac{q-1}{\lambda}$, then $I\leq p^e\frac{q^{r-1}-1}{\lambda}$.
		
		$(3)$ If $\delta>\frac{n}{p^e}$, then $I<p^e$ and $J=1$.
	\end{lemma}
	\begin{proof}
		For $(1)$, by Lemma \ref{lem:coset-leader} and $1\in T$, we have $-p^e\notin S$, so $J\leq p^e$.
		
		For $(2)$, if $\delta>\frac{q-1}{\lambda}$, then $$\frac{q-1}{\lambda}\in\left\{\frac{q-1}{\lambda}q^i\bmod n:i\geq0\right\}= C_{\frac{q-1}{\lambda}}\subseteq \bigcup\limits_{j=1}^{\delta-1}C_j=T$$ and so, $\frac{q-1}{\lambda}q^{r-1}\bmod n\in T$. Note that
		$$
		-p^e\left(\frac{q-1}{\lambda}q^{r-1}\right)\equiv p^e\left(n-\frac{q-1}{\lambda}q^{r-1}\right)
		=p^e\frac{q^{r-1}-1}{\lambda}\pmod n,
		$$
		By $S=\Z_n\setminus T^{-p^e},$
		where $T^{-p^e}=\{-ip^e\bmod n:i\in T\},$ we have
		$$p^e\frac{q^{r-1}-1}{\lambda}\notin S\Longrightarrow I\leq p^e\frac{q^{r-1}-1}{\lambda}.$$
		
		For $(3)$, if $\delta>\frac{n}{p^e}$, then by $r\geq3$, we have
		$$
		n=\frac{q^r-1}{\lambda}
		\geq\frac{q^r-1}{q-1}
		=1+q+\cdots+q^{r-1}>q.
		$$
		Thus,
		$$
		\frac{n}{p^e}>\frac{q}{p^e}=p^{m-e},
		$$
		furthermore,
		$$1\leq p^{m-e}
		\leq\left\lfloor\frac{n}{p^e}\right\rfloor
		\leq\frac{n}{p^e}<\delta.$$
		And so,
		$$
		p^{m-e},\quad
		\left\lfloor\frac{n}{p^e}\right\rfloor
		\in T.
		$$
		By $p^{m-e}\in T$, we have
		$$
		-p^ep^{m-e}=-q\in T^{-p^e},
		$$
		it means $-q\notin S$. Note that $C_{-q}=C_{-1}$, then $-1\notin S$, thus, by the definition of $J$, we have $J=1$.
		
		By $\left\lfloor\frac{n}{p^e}\right\rfloor\in T,$ we have
		$$
		-p^e\left\lfloor\frac{n}{p^e}\right\rfloor
		\bmod n\in T^{-p^e}.
		$$
		Note that
		$$
		-p^e\left\lfloor\frac{n}{p^e}\right\rfloor
		\equiv n-p^e\left\lfloor\frac{n}{p^e}\right\rfloor
		\pmod n.
		$$
		By $\left\lfloor\frac{n}{p^e}\right\rfloor\leq \frac{n}{p^e}< \left\lfloor\frac{n}{p^e}\right\rfloor+1$, we have
		$$
		0\leq n-p^e\left\lfloor\frac{n}{p^e}\right\rfloor<p^e.
		$$
		Note that $\gcd(n,p)=1$, then $p^e\nmid n$, furthermore,
		$$
		1\leq n-p^e\left\lfloor\frac{n}{p^e}\right\rfloor<p^e.
		$$
		Since $S=\Z_n\setminus T^{-p^e}$, we obtain
		$$
		n-p^e\left\lfloor\frac{n}{p^e}\right\rfloor
		\notin S.
		$$
		By the definition of $I$, we have
		$$
		I\leq n-p^e\left\lfloor\frac{n}{p^e}\right\rfloor
		<p^e.
		$$
	\end{proof}

\subsection{The proof of main result}
	
{\bf The proof of Theorem \ref{main-theorem}:} It is easy to know that we only prove
$$
\C_{(q,n,\delta,1)}
\text{ is }e\text{-Galois dually-BCH}
\iff \delta\geq D(q,r,\lambda).
$$

{\bf For the sufficiency,}
by Lemma~\ref{lem:largest-leader}, we have
$D(q,r,\lambda)=\Delta+1$.
Suppose that $D(q,r,\lambda)\leq\delta\leq n$.
Since $\Delta$ is the largest $q$-cyclotomic coset leader
modulo $n$, for any $i\in\Z_n\setminus\{0\}$, we have
\[
1\leq\CL_{n}(i)\leq\Delta=D(q,r,\lambda)-1\leq\delta-1.
\]
Hence,
\[
i\in C_{\CL_{n}(i)}
\subseteq\bigcup\limits_{j=1}^{\delta-1}C_j=T.
\]
Together with $0\notin T$, this gives
\[
T=\Z_n\setminus\{0\}.
\]
Since $\gcd(p^e,n)=1$, we obtain
\[
S=\Z_n\setminus T^{-p^e}=\{0\}=C_0.
\]
It follows that
\[
\C_{(q,n,\delta,1)}^{\perp_e}
=\C_{(q,n,2,0)}.
\]
Therefore, $\C_{(q,n,\delta,1)}$ is an $e$-Galois
dually-BCH code with respect to $\beta$.

For the necessity, we prove the contrapositive.
Suppose that $\delta\leq D(q,r,\lambda)-1$.
We show that $\C_{(q,n,\delta,1)}$
is not an $e$-Galois dually-BCH code. By Theorem \ref{non-dually-BCH}, we only prove that there exist integers $A$ and $B$ with $1\leq A,B<n$
and an element $z\in S$ such that
$$
\begin{cases}
	A,-B\notin S,\\
	\CL_{n}(z)\geq A,\\
	\CL_{n}(-z)\geq B.
\end{cases}
$$
Note that $
I,-J\notin S,$ then by  Remark \ref{remarkIJ}, we can take $A=I$ and $B=J$, then we only prove that there exist an element $z\in S$ such that
$$
\begin{cases}
	z\in S,\\
	\CL_{n}(z)\geq I,\\
	\CL_{n}(-z)\geq J.
\end{cases}
$$
For any $z\in\mathbb Z_n\setminus\{0\}$, by Lemma \ref{lem:coset-leader}, we know that
$$-p^e x\in S
\Longleftrightarrow \CL_{n}(x)\geq\delta.$$
Then
$$qz=-p^e\cdot\left(-p^{m-e}z\right)\in S
\Longleftrightarrow \CL_{n}(-p^{m-e}z)\geq\delta.$$
Note that
$$
C_{qz}=C_z,
$$
Thus,
$$qz\in S\Longleftrightarrow C_{qz}\subseteq S\Longleftrightarrow C_z\subseteq S\Longleftrightarrow z\in S.
$$
And so,
$$z\in S
\Longleftrightarrow \CL_{n}(-p^{m-e}z)\geq\delta.$$
Hence, we only prove that there exist an element $z\in S$ such that
$$
\begin{cases}
	\CL_{n}(-p^{m-e}z)\geq\delta,\\
	\CL_{n}(z)\geq I,\\
	\CL_{n}(-z)\geq J.
\end{cases}
$$

	Now, by dividing the range $\delta$ into three cases, we prove the existence of $z$.
	\begin{lemma}\label{lem:small}
		If $2\leq\delta\leq\frac{q-1}{\lambda}$, then there
		exists an integer $z$ with $1\leq z<n$ such that
		\[
		\begin{cases}
			\CL_{n}(-p^{m-e}z)\geq\delta,\\
			\CL_{n}(z)\geq I,\\
			\CL_{n}(-z)\geq J.
		\end{cases}
		\]
	\end{lemma}
	
	\begin{proof}
		Firstly, we construct an integer $z$ with $1\leq z<n$.
		
		It is easy to know that there exist integers $\mu$ and  $\tau$ with $0\leq \tau<q$
		such that
		$$
		\lambda p^e=\mu q+\tau.
		$$
		Since $1\leq\lambda\leq q-1$, we have
		\[
		0\leq\mu
		=\left\lfloor\frac{\lambda p^e}{q}\right\rfloor
		\leq\frac{\lambda p^e}{q}<p^e.
		\]
		By $q=p^m$ and $\lambda \mid q-1$, we have $\gcd(\lambda,p)=1$, furthermore, by
		$1\leq e\leq m-1$, we have the following two statements.
		
		(1) If $q\mid\lambda p^e$, then by $1\leq e\leq m-1$, we have $p\mid p^{m-e}\mid \lambda$, which is a contradiction.
		
		(2) By $\lambda p^e=\mu q+\tau$, we have
		$$
		\tau=\lambda p^e-\mu q=\lambda p^e-\mu p^m=p^e(\lambda-\mu p^{m-e}),
		$$
		it means $p^e\mid \tau$. And $\tau>0$, otherwise, if $\tau=0$, then $\lambda p^e=\mu q$, i.e., $\lambda=\mu p^{m-e}$, which is contradict with $\gcd(\lambda,q)=1$.
		
		Hence,
		\[
		2\leq p^e\leq \tau\leq q-1.
		\]
		Moreover, since $\lambda\mid(q-1)$, we have
		$$\frac{q-1}{\lambda}\tau=\frac{q-1}{\lambda}(\lambda p^e-\mu q)\equiv(q-1)p^e \equiv-p^e\pmod q\equiv q-p^e\pmod q.$$
		Then there exists an integer $t$ such that
		$$
		\frac{q-1}{\lambda}\tau=tq-p^e.
		$$
		Since $
		\frac{q-1}{\lambda}\tau
		\geq2p^e\geq4>0$, we have $t\geq1$. Together with $$p^e\leq p^{m-1}=\frac{q}{p}\leq\frac{q}{2},$$
		we have
		\[
		\frac{q-1}{\lambda}\tau
		\geq q-p^e
		\geq\frac{q}{2}
		>\frac{q-1}{2}.
		\]
		Consequently, $1\leq\lambda<2\tau$.
		
		Next, we show that there exist integers
		$d_0,d_1,\ldots,d_{r-1}$ satisfying
		$$
		\begin{cases}
			1\leq d_i\leq \tau-1,\\
			0\leq i\leq r-1,\\
			\sum\limits_{i=0}^{r-1}d_i\equiv0\pmod\lambda.
		\end{cases}
		$$
		
		If $\tau=2$, then $p^e=2$.
		Since $2\leq\frac{q-1}{\lambda}$, we have
		\[
		\lambda p^e=2\lambda\leq q-1<q.
		\]
		Thus, by $\lambda p^e=\mu q+\tau$, we have $\mu=0$ and $\tau=2\lambda=2$, which implies that $\lambda=1$.
		In this case, it suffices to take
		$$d_0=d_1=\cdots=d_{r-1}=1.$$
		
		If $\tau\geq3$, we consider the following two cases.
		
		\textbf{Case 1.} $r\leq\lambda$.
		
		Since $1\leq\lambda<2\tau$ and $r\geq3$, we have
		\[
		2\leq\lambda-r+2
		\leq(2\tau-1)-3+2
		=2(\tau-1).
		\]
		One can take
		$$
		\begin{cases}
			d_0=\left\lfloor\frac{\lambda-r+2}{2}\right\rfloor,\\
			d_1=\left\lceil\frac{\lambda-r+2}{2}\right\rceil\\
			d_2=d_3=\cdots=d_{r-1}=1,
		\end{cases}
		$$
		we obtain $1\leq d_i\leq\tau-1$ for all
		$0\leq i\leq r-1$ and
		\[
		\sum_{i=0}^{r-1}d_i
		=\lambda-r+2+r-2
		=\lambda\equiv0\pmod\lambda.
		\]
		
		\textbf{Case 2.} $r>\lambda$.
		
		Let $s=(-r)\bmod\lambda$. Then
		\[
		0\leq s\leq\lambda-1<r
		\quad\text{and}\quad
		r+s\equiv0\pmod\lambda.
		\]
		One can take
		\[
		d_i=
		\begin{cases}
			2,&0\leq i<s,\\
			1,&s\leq i\leq r-1,
		\end{cases}
		\]
		we obtain $1\leq d_i\leq2\leq\tau-1$ for all
		$0\leq i\leq r-1$ and
		\[
		\sum_{i=0}^{r-1}d_i
		=2s+(r-s)
		=r+s\equiv0\pmod\lambda.
		\]
		And so, for $\tau\geq 2$, there exist integers
		$d_0,d_1,\ldots,d_{r-1}$ satisfying
		$$
		\begin{cases}
			1\leq d_i\leq \tau-1,\\
			0\leq i\leq r-1,\\
			\sum\limits_{i=0}^{r-1}d_i\equiv0\pmod\lambda.
		\end{cases}
		$$
		Let
		$$
		Z=\sum_{i=0}^{r-1}d_iq^i.
		$$
		Since $q\equiv1\pmod\lambda$, we have
		$$
		Z\equiv\sum_{i=0}^{r-1}d_i
		\equiv0\pmod\lambda.
		$$
		Moreover, since $1\leq d_i\leq \tau-1\leq q-2$,
		we have
		$$
		0<Z=\sum_{i=0}^{r-1}d_iq^i\leq(q-2)\sum_{i=0}^{r-1}q^i<(q-1)\sum_{i=0}^{r-1}q^i=(q-1)\frac{q^r-1}{q-1}=q^r-1.
		$$
		Thus,
		$$
		0<\frac{Z}{\lambda}<\frac{q^r-1}{\lambda}=n.
		$$
		Therefore, there exists a integer
		$$
		z=n-\frac{Z}{\lambda}
		$$
		satisfy $1\leq z<n$.
		
		We now verify the three desired inequalities.
		
		\textbf{(1) $\CL_{n}(-p^{m-e}z)\geq\delta$.}
		
		Let $\sigma_{1}=\CL_{n}(-p^{m-e}z)$. Suppose  $\sigma_{1}<\delta\leq\frac{q-1}{\lambda}.$
		By $\sigma_{1}\in C_{-p^{m-e}z}$, we know that there exists a
		non-negative integer $j$ such that
		$$
		\sigma_{1}\equiv-p^{m-e}zq^j\pmod n.
		$$
		Multiplying both sides by $p^e$, we obtain
		$$
		p^e\sigma_{1}\equiv-zq^{j+1}\pmod n.
		$$
		Since $\lambda n=q^r-1$ and
		$-\lambda z\equiv Z\pmod{q^r-1}$, we have
		$$
		\lambda p^e\sigma_1
		\equiv-\lambda zq^{j+1}
		\equiv Zq^{j+1}\pmod{q^r-1}.
		$$
		By $Z=\sum\limits_{i=0}^{r-1}d_iq^i$ and
		$q^r\equiv1\pmod{q^r-1}$, we have
		$$ \lambda p^e\sigma_1 \equiv\sum_{i=0}^{r-1}d_iq^{i+j+1} \equiv\sum_{i=0}^{r-1}
		d_iq^{(i+j+1)\bmod r}\pmod{q^r-1}.
		$$
		On the one hand, since
		$1\leq\sigma_1<\frac{q-1}{\lambda}$ and $p^e<q$,
		we have
		\[
		0<\lambda p^e\sigma_1
		<(q-1)p^e<q^2<q^r-1.
		\]
		On the other hand, since
		\[
		\{(i+j+1)\bmod r:0\leq i\leq r-1\}
		=\{0,1,\ldots,r-1\}
		\]
		and $1\leq d_i\leq\tau-1\leq q-2$, we obtain
		$$
		q^2<1+q+\cdots+q^{r-1}=\sum_{i=0}^{r-1}q^{(i+j+1)\bmod r}\leq\sum_{i=0}^{r-1}d_iq^{(i+j+1)\bmod r}\leq(q-2)\sum_{i=0}^{r-1}q^i<(q-1)\sum_{i=0}^{r-1}q^i=q^r-1.
		$$
		Since both $\lambda p^e\sigma_1$ and
		$\sum\limits_{i=0}^{r-1}d_iq^{(i+j+1)\bmod r}$ belong to
		$(0,q^r-1)$ and are congruent modulo $q^r-1$, we have
		\[
		\lambda p^e\sigma_1
		=\sum_{i=0}^{r-1}d_iq^{(i+j+1)\bmod r}
		>q^2,
		\]
		which contradicts $\lambda p^e\sigma_1<q^2$.
		Therefore,
		$$
		\CL_{n}(-p^{m-e}z)
		\geq\frac{q-1}{\lambda}\geq\delta.
		$$
		
		\textbf{(2) $\CL_{n}(z)\geq I$.}
		
		Since $q^r\equiv1\pmod{q^r-1}$ and
		$1\leq d_i\leq\tau-1\leq q-2$, for any
		$0\leq j\leq r-1$, by
		$$\{(i+j)\bmod r:0\leq i\leq r-1\}
		=\{0,1,\ldots,r-1\},$$
		we have
		$$
		\begin{aligned}
			Zq^j\bmod(q^r-1)
			&=\sum_{i=0}^{r-1}d_iq^{(i+j)\bmod r}\\
			&\leq(\tau-1)\sum_{i=0}^{r-1}q^i\\
			&=(\tau-1)q^{r-1}
			+(\tau-1)\sum_{i=0}^{r-2}q^i\\
			&<(\tau-1)q^{r-1}
			+(q-1)\sum_{i=0}^{r-2}q^i\\
			&=(\tau-1)q^{r-1}+q^{r-1}-1\\
			&=\tau q^{r-1}-1\\
			&<\tau q^{r-1}.
		\end{aligned}
		$$
		Moreover, since $\lambda p^e=\mu q+\tau$, we have
		$$
		\lambda p^eq^{r-1}=\mu q^r+\tau q^{r-1}\equiv\tau q^{r-1}+\mu\pmod{q^r-1}.
		$$
		Since $0\leq\mu<p^e<q$, $2\leq\tau\leq q-1$
		and $r\geq3$, we have
		$$
		0<\tau q^{r-1}+\mu
		\leq(q-1)q^{r-1}+q-1
		<q^r-1.
		$$
		Hence,
		$$
		\lambda p^eq^{r-1}\bmod(q^r-1)
		=\tau q^{r-1}+\mu.
		$$
		It follows that
		$$\max_{0\leq j\leq r-1}
		\{Zq^j\bmod(q^r-1)\}<\tau q^{r-1}\leq\tau q^{r-1}+\mu=\lambda p^eq^{r-1}\bmod(q^r-1)\leq\max_{0\leq j\leq r-1}
		\{\lambda p^eq^j\bmod(q^r-1)\}.$$
		Since $z\equiv-\frac{Z}{\lambda}\pmod n$ and
		$1\leq\frac{Z}{\lambda},p^e<n$, it follows from
		Lemma~\ref{lem:lift}~(2) that
		\[
		\begin{aligned}
			\lambda\CL_{n}(z)
			&=\lambda\CL_{n}\left(-\frac{Z}{\lambda}\right)\\
			&=q^r-1-\max_{0\leq j\leq r-1}
			\{Zq^j\bmod(q^r-1)\}\\
			&>q^r-1-\max_{0\leq j\leq r-1}
			\{\lambda p^eq^j\bmod(q^r-1)\}\\
			&=\lambda\CL_{n}(-p^e).
		\end{aligned}
		\]
		Since $1\in T$ and $S=\Z_n\setminus T^{-p^e}$,
		we have $-p^e\notin S$.
		Since $S$ is a union of $q$-cyclotomic cosets modulo $n$,
		we obtain
		\[
		C_{-p^e}\cap S=\emptyset.
		\]
		In particular, $\CL_{n}(-p^e)\notin S$.
		Together with $0\in S$, this implies that
		$\CL_{n}(-p^e)\geq1$.
		By the minimality of $I$, we have
		$$
		I\leq\CL_{n}(-p^e)<\CL_{n}(z).
		$$
		
		\textbf{(3) $\CL_{n}(-z)\geq J$.}
		
		Since $1\leq d_i\leq\tau-1\leq q-2$ and
		$q^r\equiv1\pmod{q^r-1}$, for any $0\leq j\leq r-1$,
		we have
		$$Zq^j\bmod(q^r-1)=\sum_{i=0}^{r-1}d_iq^{(i+j)\bmod r}\geq\sum_{i=0}^{r-1}q^{(i+j)\bmod r}=\sum_{i=0}^{r-1}q^i=\frac{q^r-1}{q-1}.$$
		Hence,
		\[
		\CL_{q^r-1}(Z)
		=\min_{0\leq j\leq r-1}
		\{Zq^j\bmod(q^r-1)\}
		\geq\frac{q^r-1}{q-1}.
		\]
		Since $-z\equiv\frac{Z}{\lambda}\pmod n$,
		it follows from Lemma~\ref{lem:lift}~(1) that
		$$\CL_{n}(-z) =\CL_{n}\left(\frac{Z}{\lambda}\right) =\frac{\CL_{q^r-1}(Z)}{\lambda} \geq\frac{q^r-1}{\lambda(q-1)} =\frac{n}{q-1}.$$
		Since $r\geq3$ and $\lambda\leq q-1$, we have
		\[
		n=\frac{q^r-1}{\lambda}
		\geq\frac{q^r-1}{q-1}
		=1+q+\cdots+q^{r-1}>q^2.
		\]
		Therefore, by Lemma~\ref{lem:missing-elements}~(1),
		we obtain
		\[
		\CL_{n}(-z)\geq\frac{n}{q-1}
		>\frac{q^2}{q-1}>q>p^e\geq J.
		\]
		
		This completes the proof.
	\end{proof}
	
	\begin{lemma}\label{lem:middle}
		If $\frac{q-1}{\lambda}<\delta\leq\frac{n}{p^e}$, then there
		exists an integer $z$ with $1\leq z<n$ such that
		$$
		\begin{cases}
			\CL_{n}(-p^{m-e}z)\geq\delta,\\
			\CL_{n}(z)\geq I,\\
			\CL_{n}(-z)\geq J.
		\end{cases}
		$$
	\end{lemma}

\begin{proof}
	By Lemma~\ref{lem:missing-elements}~(1)--(2), we have
	\[
	I\leq p^e\frac{q^{r-1}-1}{\lambda}
	\quad\text{and}\quad J\leq p^e.
	\]
	Firstly, according to whether $q>4$ or $q=4$,
	we distinguish the following two cases to construct
	an integer $z$ with $1\leq z<n$.
	
	\textbf{Case 1.} $q>4$.
	
	We first show that there exist integers $u_i$ and $v_i$
	for $0\leq i\leq r-1$ satisfying
	\[
	\begin{cases}
		1\leq u_i\leq p^e-1,\\
		0\leq v_i\leq p^{m-e}-2,\\
		\displaystyle\sum_{i=0}^{r-1}(p^{m-e}u_i+v_i)
		\equiv0\pmod{q-1}.
	\end{cases}
	\]
	
	Note that for any nonnegative integers $s$ and $L$
	with $s\leq3L$, there exist integers $s_0,s_1,s_2$
	such that
	\[
	0\leq s_0,s_1,s_2\leq L
	\quad\text{and}\quad
	s_0+s_1+s_2=s.
	\]
	Indeed, it suffices to take
	\[
	s_0=\min\{s,L\},\quad
	s_1=\min\{s-s_0,L\},\quad
	s_2=s-s_0-s_1.
	\]
	
	Since $q=p^ep^{m-e}>4$ and $1\leq e\leq m-1$,
	we distinguish the following three subcases.
	
	\textbf{Case 1.1.} $p^e\geq3$ and $p^{m-e}\geq3$.
	
	Let $$	s=(-rp^{m-e})\bmod(q-1).$$
	Then $
	0\leq s\leq q-2$ and $rp^{m-e}+s\equiv0\pmod{q-1}$. It is easy to know that there exist non-negative
	integers $\mu$ and $\tau$ such that
	\[
	s=\mu p^{m-e}+\tau,\qquad
	0\leq\tau\leq p^{m-e}-1.
	\]
	Since $s<q=p^ep^{m-e}$, we have
	$0\leq\mu\leq p^e-1$.
By $p^e\geq3$ and $p^{m-e}\geq3$, we have
$$
0\leq\mu\leq p^e-1<3(p^e-2)
$$
and
$$
0\leq\tau\leq p^{m-e}-1<3(p^{m-e}-2).
$$
	Thus, there exist integers $\mu_i$ and $\tau_i$
	for $0\leq i\leq2$ such that
	\[
	\begin{cases}
		0\leq\mu_i\leq p^e-2,\\
		0\leq\tau_i\leq p^{m-e}-2,\\
		\mu_0+\mu_1+\mu_2=\mu,\\
		\tau_0+\tau_1+\tau_2=\tau.
	\end{cases}
	\]
	Since $r\geq3$, take
	\[
	u_i=
	\begin{cases}
		1+\mu_i,&0\leq i\leq2,\\
		1,&3\leq i\leq r-1,
	\end{cases}
	\qquad
	v_i=
	\begin{cases}
		\tau_i,&0\leq i\leq2,\\
		0,&3\leq i\leq r-1.
	\end{cases}
	\]
	Then $1\leq u_i\leq p^e-1$,
	$0\leq v_i\leq p^{m-e}-2$.
By the choices of $u_i$ and $v_i$, we have
\[
\begin{aligned}
	\sum_{i=0}^{r-1}u_i
	&=(1+\mu_0)+(1+\mu_1)+(1+\mu_2)+(r-3)\\
	&=r+\mu_0+\mu_1+\mu_2\\
	&=r+\mu
\end{aligned}
\]
and
\[
\sum_{i=0}^{r-1}v_i
=\tau_0+\tau_1+\tau_2=\tau.
\]
It follows from $s=\mu p^{m-e}+\tau$ and
$s\equiv-rp^{m-e}\pmod{q-1}$ that
\[
\begin{aligned}
	\sum_{i=0}^{r-1}(p^{m-e}u_i+v_i)
	&=p^{m-e}\sum_{i=0}^{r-1}u_i
	+\sum_{i=0}^{r-1}v_i\\
	&=p^{m-e}(r+\mu)+\tau\\
	&=rp^{m-e}+\mu p^{m-e}+\tau\\
	&=rp^{m-e}+s\\
	&\equiv0\pmod{q-1}.
\end{aligned}
\]
	
	\textbf{Case 1.2.} $p^e=2$.
	
	In this case, $p=2$, $e=1$ and $q=2p^{m-e}$.
	Since $q>4$, we have $p^{m-e}\geq4$.
	
	Let
	\[
	s=(-rp^{m-e})\bmod(q-1).
	\]
	Since $p^{m-e}\geq4$, we have
$$0\leq s \leq q-2 =2p^{m-e}-2 \leq3(p^{m-e}-2).$$
	Thus, there exist integers $v_0,v_1,v_2$ such that
	\[
	0\leq v_0,v_1,v_2\leq p^{m-e}-2
	\quad\text{and}\quad
	v_0+v_1+v_2=s.
	\]
	Take $u_i=1$ for $0\leq i\leq r-1$ and
	$v_i=0$ for $3\leq i\leq r-1$.
	Then
	\[
	\begin{aligned}
		\sum_{i=0}^{r-1}(p^{m-e}u_i+v_i)
		&=rp^{m-e}+v_0+v_1+v_2\\
		&=rp^{m-e}+s\\
		&\equiv0\pmod{q-1}.
	\end{aligned}
	\]
	
	\textbf{Case 1.3.} $p^{m-e}=2$.
	
	In this case, $p=2$, $m-e=1$ and $q=2p^e$.
	Since $q>4$, we have $p^e\geq4$.
	
	Let
	\[
	s=(-r)\bmod(q-1).
	\]
	Since $p^e\geq4$, we have
$$0\leq s \leq q-2 =2p^e-2 \leq3(p^e-2).$$
	Thus, there exist integers $u_0,u_1,u_2$ such that
	\[
	1\leq u_0,u_1,u_2\leq p^e-1
	\]
	and
	\[
	(u_0-1)+(u_1-1)+(u_2-1)=s.
	\]
	Take $u_i=1$ for $3\leq i\leq r-1$ and
	$v_i=0$ for $0\leq i\leq r-1$.
	Then
$$\sum_{i=0}^{r-1}(p^{m-e}u_i+v_i) =2\sum_{i=0}^{r-1}u_i =2(s+3+r-3) \equiv0\pmod{q-1}.$$
	
	In all three subcases, the desired integers
	$u_i$ and $v_i$ exist.
	
Then, one can take $d_i=p^{m-e}u_i+v_i$ and $$X=\sum_{i=0}^{r-1}d_iq^i.$$
	Since $1\leq u_i\leq p^e-1$ and
	$0\leq v_i\leq p^{m-e}-2$, we have
$$p^{m-e}\leq d_i \leq p^{m-e}(p^e-1)+p^{m-e}-2 =q-2.$$
	Moreover, since $q\equiv1\pmod{q-1}$, we have
$$X \equiv\sum_{i=0}^{r-1}d_i =\sum_{i=0}^{r-1}(p^{m-e}u_i+v_i) \equiv0\pmod{q-1}.$$
	Since $\lambda\mid(q-1)$, we obtain $\lambda\mid X$.
	Also, since $p^{m-e}\leq d_i\leq q-2$, we have
	\[
	0<X\leq(q-2)\sum_{i=0}^{r-1}q^i
	<(q-1)\sum_{i=0}^{r-1}q^i=q^r-1.
	\]
	Therefore,
	\[
	x=\frac{X}{\lambda}
	\]
	is an integer with $1\leq x<n$.
	
And so, we take
	\[
	z=(-p^ex)\bmod n.
	\]
	Since $\gcd(p^e,n)=1$ and $1\leq x<n$,
	we have $1\leq z<n$.
	
	We now verify the three desired inequalities.
	
	\textbf{(1) $\CL_{n}(-p^{m-e}z)\geq\delta$.}
	
	Since $z\equiv-p^ex\pmod n$, we have
	\[
	-p^{m-e}z\equiv p^{m-e}p^ex=qx\pmod n.
	\]
	Note that $C_{qx}=C_x$. Then
	\[
	\CL_{n}(-p^{m-e}z)=\CL_{n}(qx)=\CL_{n}(x).
	\]
	
	Since $q^r\equiv1\pmod{q^r-1}$, for any
	$0\leq j\leq r-1$, we have
$$Xq^j =\sum_{i=0}^{r-1}d_iq^{i+j} \equiv\sum_{i=0}^{r-1}
		d_iq^{(i+j)\bmod r}\pmod{q^r-1}.$$
	By $p^{m-e}\leq d_i\leq q-2$ and
	\[
	\{(i+j)\bmod r:0\leq i\leq r-1\}
	=\{0,1,\ldots,r-1\},
	\]
	we obtain
$$0<p^{m-e}\sum_{i=0}^{r-1}q^i \leq\sum_{i=0}^{r-1}d_iq^{(i+j)\bmod r} \leq(q-2)\sum_{i=0}^{r-1}q^i <q^r-1,$$
it means that $\sum\limits_{i=0}^{r-1}d_iq^{(i+j)\bmod r}$ is the least nonnegative residue of
$Xq^j$ modulo $q^r-1$.	Hence,
$$Xq^j\bmod(q^r-1) =\sum_{i=0}^{r-1}d_iq^{(i+j)\bmod r} \geq p^{m-e}\frac{q^r-1}{q-1}.$$
	Since $X=\lambda x$, by Lemma~\ref{lem:lift}~(1),
	we obtain
	\[
	\begin{aligned}
		\CL_{n}(-p^{m-e}z)
		&=\CL_{n}(x)\\
		&=\frac{\CL_{q^r-1}(X)}{\lambda}\\
		&=\frac{1}{\lambda}
		\min_{0\leq j\leq r-1}
		\{Xq^j\bmod(q^r-1)\}\\
		&\geq\frac{p^{m-e}(q^r-1)}
		{\lambda(q-1)}\\
		&=\frac{p^{m-e}n}{q-1}\\
		&>\frac{p^{m-e}n}{q}\\
		&=\frac{n}{p^e}\geq\delta.
	\end{aligned}
	\]
	
\textbf{(2) $\CL_{n}(z)\geq I$.}

Since $d_i=p^{m-e}u_i+v_i$, we have
\[
p^ed_i=qu_i+p^ev_i.
\]
It follows that
\[
\begin{aligned}
	p^eX
	&=\sum_{i=0}^{r-1}p^ed_iq^i\\
	&=\sum_{i=0}^{r-1}(qu_i+p^ev_i)q^i\\
	&=\sum_{i=0}^{r-1}u_iq^{i+1}
	+\sum_{i=0}^{r-1}p^ev_iq^i\\
	&=u_{r-1}q^r+\sum_{i=0}^{r-2}u_iq^{i+1}
	+\sum_{i=0}^{r-1}p^ev_iq^i\\
	&=u_{r-1}q^r+\sum_{i=1}^{r-1}u_{i-1}q^i
	+\sum_{i=0}^{r-1}p^ev_iq^i.
\end{aligned}
\]
Since $q^r\equiv1\pmod{q^r-1}$, we obtain
\[
\begin{aligned}
	p^eX
	&\equiv u_{r-1}+\sum_{i=1}^{r-1}u_{i-1}q^i
	+\sum_{i=0}^{r-1}p^ev_iq^i
	\pmod{q^r-1}\\
	&=(p^ev_0+u_{r-1})
	+\sum_{i=1}^{r-1}(p^ev_i+u_{i-1})q^i
	\pmod{q^r-1}.
\end{aligned}
\]
Let
\[
w_i=
\begin{cases}
	p^ev_0+u_{r-1},&i=0,\\
	p^ev_i+u_{i-1},&1\leq i\leq r-1.
\end{cases}
\]
Then
\[
p^eX\equiv\sum_{i=0}^{r-1}w_iq^i\pmod{q^r-1}.
\]
Since $1\leq u_i\leq p^e-1$ and
$0\leq v_i\leq p^{m-e}-2$, we have
$$ 1\leq w_i \leq p^e(p^{m-e}-2)+p^e-1 =q-p^e-1
$$
for all $0\leq i\leq r-1$.

Since $q^r\equiv1\pmod{q^r-1}$, for any
$0\leq j\leq r-1$, we have
$$p^eXq^j \equiv\sum_{i=0}^{r-1}w_iq^{i+j} \equiv\sum_{i=0}^{r-1}
	w_iq^{(i+j)\bmod r}\pmod{q^r-1}.$$
By $1\leq w_i\leq q-p^e-1$ and
\[
\{(i+j)\bmod r:0\leq i\leq r-1\}
=\{0,1,\ldots,r-1\},
\]
we obtain
$$0<\sum_{i=0}^{r-1}q^i \leq\sum_{i=0}^{r-1}w_iq^{(i+j)\bmod r} \leq(q-p^e-1)\sum_{i=0}^{r-1}q^i <(q-1)\sum_{i=0}^{r-1}q^i =q^r-1.$$
Hence, $\sum\limits_{i=0}^{r-1}w_iq^{(i+j)\bmod r}$
is the least nonnegative residue of $p^eXq^j$
modulo $q^r-1$.
Thus,
\begin{equation}\label{lowbound}
\frac{q^r-1}{q-1} \leq p^eXq^j\bmod(q^r-1) =\sum_{i=0}^{r-1}w_iq^{(i+j)\bmod r} \leq(q-p^e-1)\frac{q^r-1}{q-1}.
\end{equation}

On the other hand, since $z\equiv-p^ex\pmod n$,
we have
\[
n-z\equiv p^ex\pmod n.
\]
Together with $X=\lambda x$ and $\lambda n=q^r-1$,
we obtain
\[
\lambda(n-z)\equiv\lambda p^ex
=p^eX\pmod{q^r-1}.
\]
Since $1\leq n-z<n$ and
$-(n-z)\equiv z\pmod n$, by
Lemma~\ref{lem:lift}~(2) applied to $n-z$, we obtain
\[
\begin{aligned}
	\lambda\CL_{n}
	&=\lambda\CL_{n}(-(n-z))\\
	&=q^r-1-\max_{0\leq j\leq r-1}
	\{\lambda(n-z)q^j\bmod(q^r-1)\}\\
	&=q^r-1-\max_{0\leq j\leq r-1}
	\{p^eXq^j\bmod(q^r-1)\}\\
	&\geq q^r-1-(q-p^e-1)
	\frac{q^r-1}{q-1}\\
	&=\left(q-1-(q-p^e-1)\right)
	\frac{q^r-1}{q-1}\\
	&=p^e\frac{q^r-1}{q-1}.
\end{aligned}
\]
Note that
\[
\frac{q^r-1}{q-1}
=1+q+\cdots+q^{r-1}>q^{r-1}-1.
\]
It follows from Lemma~\ref{lem:missing-elements}~(2)
that
$$\CL_{n}(z) \geq p^e\frac{q^r-1}{\lambda(q-1)} >p^e\frac{q^{r-1}-1}{\lambda} \geq I.$$
	
\textbf{(3) $\CL_{n}(-z)\geq J$.}

Since $-z\equiv p^ex\pmod n$, $X=\lambda x$
and $\lambda n=q^r-1$, we have
\[
\lambda(n-z)\equiv\lambda p^ex
=p^eX\pmod{q^r-1}.
\]
By the equation \eqref{lowbound}, for any $0\leq j\leq r-1$, we have
$$p^eXq^j\bmod(q^r-1)\geq \frac{q^r-1}{q-1}.$$
Consequently, by Lemma~\ref{lem:lift}~(1)
applied to $n-z$, we obtain
\[
\begin{aligned}
	\CL_{n}(-z)
	&=\CL_{n}(n-z)\\
	&=\frac{\CL_{q^r-1}(\lambda(n-z))}{\lambda}\\
	&=\frac{\CL_{q^r-1}(p^eX)}{\lambda}\\
	&=\frac{1}{\lambda}
	\min_{0\leq j\leq r-1}
	\{p^eXq^j\bmod(q^r-1)\}\\
	&\geq\frac{q^r-1}{\lambda(q-1)}\\
	&=\frac{n}{q-1}.
\end{aligned}
\]
Since $\lambda\mid(q-1)$ and $r\geq3$, we have
\[
n=\frac{q^r-1}{\lambda}
\geq\frac{q^r-1}{q-1}
=1+q+\cdots+q^{r-1}>q^2.
\]
Therefore, by Lemma~\ref{lem:missing-elements}~(1),
we obtain
\[
\CL_{n}(-z)\geq\frac{n}{q-1}
>\frac{q^2}{q-1}>q>p^e\geq J.
\]
	
 \textbf{Case 2.} $q=4$.

 In this case, $p=2$, $m=2$, $e=1$ and
 $\lambda\mid3$.
 By Lemma~\ref{lem:missing-elements}~(1)--(2), we have
 \[
 I\leq2\frac{4^{r-1}-1}{\lambda}
 \quad\text{and}\quad J\leq2.
 \]

 Let $s=r\bmod3$. Then $0\leq s\leq2$ and
 $3\mid(r-s)$.
 Since $r\geq3$, we have
 \[
 r\geq3+s\geq2s+1.
 \]
 For $0\leq i\leq r-1$, take
 \[
 d_i=
 \begin{cases}
 	0,&i=r-1-2t\text{ for some integer }0\leq t<s,\\
 	2,&\text{otherwise}.
 \end{cases}
 \]

If $s=0$, then $d_i=2$ for all $0\leq i\leq r-1$.

If $s=1$, then $d_{r-1}=0$ and all the remaining
$d_i$ are equal to $2$.

If $s=2$, then $d_{r-1}=d_{r-3}=0$ and all the
remaining $d_i$ are equal to $2$.

Thus, in each case, exactly $s$ of the integers
$d_0,d_1,\ldots,d_{r-1}$ are equal to $0$ and
the remaining $r-s$ are equal to $2$.
Since $3\mid(r-s)$, we have
\[
\sum_{i=0}^{r-1}d_i
=0\cdot s+2(r-s)
=2(r-s)\equiv0\pmod3.
\]
If $d_i=0$, then there exists an integer $t$
with $0\leq t<s$ such that
$i=r-1-2t$.
Since $r\geq2s+1$, we have
\[
i=r-1-2t
\geq r-1-2(s-1)
=r-2s+1\geq2.
\]
Hence, $d_0=2$.

Moreover, if $d_i=d_j=0$ with $i\neq j$,
then there exist distinct integers $t_1,t_2$
with $0\leq t_1,t_2<s$ such that
\[
i=r-1-2t_1,\qquad j=r-1-2t_2.
\]
It follows that
\[
|i-j|=2|t_1-t_2|\geq2.
\]
Thus, for any $0\leq i\leq r-2$, $d_i$ and
$d_{i+1}$ cannot both be zero.
Since $d_i,d_{i+1}\in\{0,2\}$, we obtain
\[
d_i+d_{i+1}\geq2,\qquad 0\leq i\leq r-2.
\]
Moreover, since $d_0=2$, we have
\[
d_{r-1}+d_0\geq2.
\]
Consequently,
\[
d_i+d_{(i+1)\bmod r}\geq2,\qquad
0\leq i\leq r-1.
\]

 Let
 \[
 X=\sum_{i=0}^{r-1}d_i4^i.
 \]
 Since $4\equiv1\pmod3$, we have
 \[
 X\equiv\sum_{i=0}^{r-1}d_i
 =2(r-s)\equiv0\pmod3.
 \]
 Since $\lambda\mid3$, we obtain $\lambda\mid X$.
 Moreover, since $d_0=2$ and $d_i\in\{0,2\}$,
 we have
 \[
 0<X\leq2\sum_{i=0}^{r-1}4^i
 =\frac{2(4^r-1)}{3}<4^r-1.
 \]
 Therefore,
 \[
 x=\frac{X}{\lambda}
 \]
 is an integer with $1\leq x<n$.

 Take
 \[
 z=
 \begin{cases}
 	(-2x)\bmod n,&\delta\leq\CL_{n}(x),\\
 	x,&\delta>\CL_{n}(x).
 \end{cases}
 \]
 Since $\gcd(2,n)=1$ and $1\leq x<n$,
 we have $1\leq z<n$.

 We now verify the three desired inequalities.

 \textbf{(1) $\CL_{n}(-p^{m-e}z)\geq\delta$.}

 Since $4^r\equiv1\pmod{4^r-1}$, for any
 $0\leq j\leq r-1$, we have
$$X4^j =\sum_{i=0}^{r-1}d_i4^{i+j} \equiv\sum_{i=0}^{r-1}
 	d_i4^{(i+j)\bmod r}\pmod{4^r-1}.$$
 Note that
 \[
 \{(i+j)\bmod r:0\leq i\leq r-1\}
 =\{0,1,\ldots,r-1\}.
 \]
Since
\[
\begin{aligned}
	(i+j)\bmod r=r-2
	&\Longleftrightarrow i=(r-2-j)\bmod r,\\
	(i+j)\bmod r=r-1
	&\Longleftrightarrow i=(r-1-j)\bmod r,
\end{aligned}
\]
the coefficients of $4^{r-2}$ and $4^{r-1}$
in the above sum are $d_{(r-2-j)\bmod r}$ and
$d_{(r-1-j)\bmod r}$, respectively.

Since
\[
d_i+d_{(i+1)\bmod r}\geq2
\]
for any $0\leq i\leq r-1$, taking
$i=(r-2-j)\bmod r$, we obtain
\[
d_{(r-2-j)\bmod r}
+d_{(r-1-j)\bmod r}\geq2.
\]
Together with $d_i\geq0$, we have
\[
\begin{aligned}
	\sum_{i=0}^{r-1}d_i4^{(i+j)\bmod r}&\geq d_{(r-2-j)\bmod r}4^{r-2}
	+d_{(r-1-j)\bmod r}4^{r-1}\\
	&\geq\left(d_{(r-2-j)\bmod r}
	+d_{(r-1-j)\bmod r}\right)4^{r-2}\\
	&\geq2\cdot4^{r-2}.
\end{aligned}
\]
On the other hand, since $d_i\leq2$, we have
$$\sum_{i=0}^{r-1}d_i4^{(i+j)\bmod r} \leq2\sum_{i=0}^{r-1}4^{(i+j)\bmod r} =2\sum_{i=0}^{r-1}4^i =\frac{2(4^r-1)}{3}<4^r-1.$$
Consequently,
\[
0<2\cdot4^{r-2}
\leq\sum_{i=0}^{r-1}d_i4^{(i+j)\bmod r}
\leq\frac{2(4^r-1)}{3}<4^r-1.
\]
 Hence,
$$2\cdot4^{r-2} \leq X4^j\bmod(4^r-1) =\sum_{i=0}^{r-1}d_i4^{(i+j)\bmod r} \leq\frac{2(4^r-1)}{3}.$$

Since $d_i\in\{0,2\}$,
 we have $\frac{d_i}{2}\in\{0,1\}$.
 Thus,
$$2X4^j =\sum_{i=0}^{r-1}2d_i4^{i+j} =\sum_{i=0}^{r-1}\frac{d_i}{2}4^{i+j+1} \equiv\sum_{i=0}^{r-1}
 	\frac{d_i}{2}4^{(i+j+1)\bmod r}
 	\pmod{4^r-1}.$$
 Similarly, since
 \[
 \frac{d_i}{2}+\frac{d_{(i+1)\bmod r}}{2}\geq1,
 \]
 we obtain
$$0<4^{r-2} \leq\sum_{i=0}^{r-1}
 	\frac{d_i}{2}4^{(i+j+1)\bmod r} \leq\sum_{i=0}^{r-1}4^i =\frac{4^r-1}{3}<4^r-1.$$
 Hence,
$$4^{r-2} \leq2X4^j\bmod(4^r-1) =\sum_{i=0}^{r-1}
 	\frac{d_i}{2}4^{(i+j+1)\bmod r} \leq\frac{4^r-1}{3}.$$

Since $\gcd(2,n)=1$ and $1\leq x<n$, we have
$1\leq 2x\bmod n<n$. Moreover, since $X=\lambda x$
and $\lambda n=4^r-1$, we have
$$
\lambda(2x\bmod n)\equiv 2X\pmod{4^r-1}.
$$
Thus, applying Lemma \ref{lem:lift} (1)--(2) to $x$ and
$2x\bmod n$, respectively, we obtain
$$\CL_{n}(x) =\frac{1}{\lambda}
 	\min_{0\leq j\leq r-1}
 	\{X4^j\bmod(4^r-1)\} \geq\frac{2\cdot4^{r-2}}{\lambda},$$
 \[
 \begin{aligned}
 	\CL_{n}(-x)
 	&=\frac{1}{\lambda}
 	\left(4^r-1-\max_{0\leq j\leq r-1}
 	\{X4^j\bmod(4^r-1)\}\right)\\
 	&\geq\frac{1}{\lambda}
 	\left(4^r-1-\frac{2(4^r-1)}{3}\right)\\
 	&=\frac{n}{3},
 \end{aligned}
 \]
$$\CL_{n}(2x) =\frac{1}{\lambda}
 	\min_{0\leq j\leq r-1}
 	\{2X4^j\bmod(4^r-1)\} \geq\frac{4^{r-2}}{\lambda}$$
 and
 \[
 \begin{aligned}
 	\CL_{n}(-2x)
 	&=\frac{1}{\lambda}
 	\left(4^r-1-\max_{0\leq j\leq r-1}
 	\{2X4^j\bmod(4^r-1)\}\right)\\
 	&\geq\frac{1}{\lambda}
 	\left(4^r-1-\frac{4^r-1}{3}\right)\\
 	&=\frac{2n}{3}.
 \end{aligned}
 \]

 If $\delta\leq\CL_{n}(x)$, then
 $z\equiv-2x\pmod n$.
 Since $-2z\equiv4x\pmod n$ and $C_{4x}=C_x$,
 we have
$$\CL_{n}(-p^{m-e}z) =\CL_{n}(-2z) =\CL_{n}(4x) =\CL_{n}(x)\geq\delta.$$

 If $\delta>\CL_{n}(x)$, then $z=x$.
 Since $\delta\leq\frac{n}{p^e}=\frac{n}{2}$,
 we have
$$\CL_{n}(-p^{m-e}z) =\CL_{n}(-2x) \geq\frac{2n}{3} >\frac{n}{2}\geq\delta.$$

 \textbf{(2) $\CL_{n}(z)\geq I$.}

 If $\delta\leq\CL_{n}(x)$, then
 $z\equiv-2x\pmod n$.
 According to (1) and Lemma~\ref{lem:missing-elements}~(2),
 we have
$$\CL_{n}(z) =\CL_{n}(-2x) \geq\frac{2n}{3} =\frac{2}{\lambda}\sum_{i=0}^{r-1}4^i >\frac{2}{\lambda}4^{r-1}>2\frac{4^{r-1}-1}{\lambda} \geq I.$$

 If $\delta>\CL_{n}(x)$, then $z=x$.
 Let
 \[
 b^{(2)}=\left\lfloor\frac{n}{8}\right\rfloor.
 \]
 Since $\lambda\mid3$ and $r\geq3$, we have
 \[
 n=\frac{4^r-1}{\lambda}
 \geq\frac{4^3-1}{3}=21.
 \]
 By (1), we obtain
$$1\leq b^{(2)} \leq\frac{n}{8}=\frac{4^r-1}{8\lambda}<\frac{4^r}{8\lambda}=\frac{2\cdot4^{r-2}}{\lambda}\leq\CL_{n}(x)<\delta.$$
 It follows that
 \[
 b^{(2)}\in\bigcup_{i=1}^{\delta-1}C_i=T
 \]
 and
 \[
 4b^{(2)}\bmod n\in C_{b^{(2)}}\subseteq T.
 \]
 Since $S=\Z_n\setminus T^{-2}$, we have
 \[
 -2\cdot4b^{(2)}\bmod n\in T^{-2}.
 \]
 By the definition of $b^{(2)}$, we have
 \[
 b^{(2)}\leq\frac{n}{8}<b^{(2)}+1,
 \]
 which implies that
 \[
 0\leq n-8b^{(2)}<8.
 \]
 Since $\gcd(n,2)=1$, we have $8\nmid n$.
 Hence,
 \[
 1\leq n-8b^{(2)}\leq7.
 \]
 Together with
 \[
 -2\cdot4b^{(2)}\equiv n-8b^{(2)}\pmod n,
 \]
 we obtain
 \[
 n-8b^{(2)}\notin S.
 \]
 By the minimality of $I$, we have
 \[
 I\leq n-8b^{(2)}\leq7.
 \]

 If $r=3$, then $s=0$ and
 \[
 X=2(1+4+4^2)=42.
 \]
 Note that
 \[
 4X-X=126=2(4^3-1).
 \]
 Since $X=\lambda x$ and $\lambda n=4^3-1$,
 we have
 \[
 4x-x=2n,
 \]
 which implies that $4x\equiv x\pmod n$.
 Hence, $C_x=\{x\}$ and
 \[
 \CL_{n}(x)=x=\frac{42}{\lambda}
 =\frac{2n}{3}>\frac{n}{2}\geq\delta,
 \]
 which contradicts $\delta>\CL_{n}(x)$.
 Therefore, $r\geq4$.
 It follows from (1) that
$$\CL_{n}(z) =\CL_{n}(x) \geq\frac{2\cdot4^{r-2}}{\lambda} \geq\frac{32}{3}>7\geq I.$$

 \textbf{(3) $\CL_{n}(-z)\geq J$.} 

 If $\delta\leq\CL_{n}(x)$, then
 $z\equiv-2x\pmod n$.
 Since $r\geq3$ and $\lambda\mid3$, by (1),
 we have
$$\CL_{n}(-z) =\CL_{n}(2x) \geq\frac{4^{r-2}}{\lambda} \geq\frac{4}{3}>1.$$
 Since $\CL_{n}(-z)$ is an integer, it follows from
 Lemma~\ref{lem:missing-elements}~(1) that
 \[
 \CL_{n}(-z)\geq2=p^e\geq J.
 \]

 If $\delta>\CL_{n}(x)$, then $z=x$.
 Since $n\geq21$, by (1), we have
$$\CL_{n}(-z) =\CL_{n}(-x) \geq\frac{n}{3} \geq7>2\geq J.$$
 This completes the proof.
\end{proof}

\begin{lemma}\label{lem:extreme}
If $\frac{n}{p^e}<\delta\leq\Delta$, then the integer
$z=(-p^e\Delta)\bmod n$ satisfies $1\leq z<n$ and
\[
\begin{cases}
	\CL_{n}(-p^{m-e}z)\geq\delta,\\
	\CL_{n}(z)\geq I,\\
	\CL_{n}(-z)\geq J.
\end{cases}
\]
\end{lemma}

\begin{proof}
Since $1\leq\Delta<n$ and $\gcd(p^e,n)=1$, we have
$p^e\Delta\not\equiv0\pmod n$. Hence $1\leq z<n$.
Moreover, by Lemma~\ref{lem:missing-elements}~(3), we have
\[
I<p^e\qquad\text{and}\qquad J=1.
\]
We now verify the three desired inequalities.

\textbf{(1) $\CL_{n}(-p^{m-e}z)\geq\delta$.}

Since $z\equiv-p^e\Delta\pmod n$, we have
\[
-p^{m-e}z\equiv p^{m-e}p^e\Delta=q\Delta\pmod n.
\]
Since $C_{q\Delta}=C_\Delta$ and $\Delta$ is a coset leader,
we obtain
\[
\CL_{n}(-p^{m-e}z)=\CL_{n}(q\Delta)=\CL_{n}(\Delta)=\Delta\geq\delta.
\]

\textbf{(2) $\CL_{n}(z)\geq I$.}

We show that $\CL_{n}(z)\geq p^e$.
Let $\sigma_2=\CL_{n}(z)$. Suppose $1\leq\sigma_2<p^e$. Since $\sigma_2\in C_z$ and $z\equiv-p^e\Delta\pmod n$, , there exists a
nonnegative integer $j$ such that
\[
\sigma_2\equiv zq^j\equiv-p^e\Delta q^j\pmod n.
\]
Multiplying both sides by $p^{m-e}$, we obtain
\[
p^{m-e}\sigma_2\equiv-\Delta q^{j+1}\pmod n.
\]
Let $Y=q^r-1-\lambda\Delta$, then by Lemma~\ref{lem:largest-leader}, we have
\[
Y=\sum_{t=1}^{\lambda}
q^{\left\lceil\frac{rt}{\lambda}\right\rceil-1}.
\]
Since $\lambda n=q^r-1$ and $-\lambda\Delta\equiv Y\pmod{q^r-1}$,
we have
\[
\lambda p^{m-e}\sigma_2\equiv Yq^{j+1}\pmod{q^r-1}.
\]

On the one hand, since $1\leq\sigma_2<p^e$ and
$\lambda\leq q-1$, we have
$$0<\lambda p^{m-e}\sigma_2 <\lambda p^{m-e}p^e =\lambda q \leq(q-1)q<q^2.$$

On the other hand, since
\[
Y=\sum_{t=1}^{\lambda}
q^{\left\lceil\frac{rt}{\lambda}\right\rceil-1}
\]
and $q^r\equiv1\pmod{q^r-1}$, we obtain
$$\lambda p^{m-e}\sigma_2 \equiv Yq^{j+1} =\sum_{t=1}^{\lambda}
	q^{\left\lceil\frac{rt}{\lambda}\right\rceil-1}
	q^{j+1} =\sum_{t=1}^{\lambda}
	q^{\left\lceil\frac{rt}{\lambda}\right\rceil+j} \equiv\sum_{t=1}^{\lambda}
	q^{\left(\left\lceil\frac{rt}{\lambda}\right\rceil+j
		\right)\bmod r}
	\pmod{q^r-1}.$$
Since
\[
0\leq
\left(\left\lceil\frac{rt}{\lambda}\right\rceil+j\right)
\bmod r
\leq r-1
\]
for any $1\leq t\leq\lambda$, we have
$$0<\lambda \leq\sum_{t=1}^{\lambda}
	q^{\left(\left\lceil\frac{rt}{\lambda}\right\rceil+j
		\right)\bmod r} \leq\lambda q^{r-1} \leq(q-1)q^{r-1} =q^r-q^{r-1}<q^r-1.$$
Moreover, since $r\geq3$, we have
\[
0<\lambda p^{m-e}\sigma_2<q^2<q^r-1.
\]
Since both sides of the above congruence belong to
$(0,q^r-1)$, we obtain
\[
\lambda p^{m-e}\sigma_2
=\sum_{t=1}^{\lambda}
q^{\left(\left\lceil\frac{rt}{\lambda}\right\rceil+j
	\right)\bmod r}
<q^2.
\]
Since each term in the above sum is positive,
for any integer $t$ with $1\leq t\leq\lambda$,
we have
$$q^{\left(\left\lceil\frac{rt}{\lambda}\right\rceil+j
		\right)\bmod r} \leq\sum_{t=1}^{\lambda}
	q^{\left(\left\lceil\frac{rt}{\lambda}\right\rceil+j
		\right)\bmod r} =\lambda p^{m-e}\sigma_2<q^2.$$
Since $q>1$, we obtain
\[
0\leq
\left(\left\lceil\frac{rt}{\lambda}\right\rceil+j\right)
\bmod r<2.
\]
Hence,
\[
\left(\left\lceil\frac{rt}{\lambda}\right\rceil+j\right)
\bmod r\in\{0,1\}.
\]

According to whether $\lambda\geq r$ or $\lambda<r$,
we distinguish the following two cases.

\textbf{Case 1.} $\lambda\geq r$.

For any integer $i$ with $1\leq i\leq r$, we have
$$\left\lceil\frac{rt}{\lambda}\right\rceil=i \Longleftrightarrow
	i-1<\frac{rt}{\lambda}\leq i \Longleftrightarrow
	\frac{(i-1)\lambda}{r}<t
	\leq\frac{i\lambda}{r}.$$
Since $\lambda\geq r$, we have
\[
\frac{i\lambda}{r}
-\frac{(i-1)\lambda}{r}
=\frac{\lambda}{r}\geq1.
\]
Thus, there exists an integer $t$ with
$1\leq t\leq\lambda$ such that
\[
\frac{(i-1)\lambda}{r}<t
\leq\frac{i\lambda}{r}.
\]
It follows that
\[
\left\{
\left\lceil\frac{rt}{\lambda}\right\rceil:
1\leq t\leq\lambda
\right\}
=\{1,2,\ldots,r\}.
\]
Consequently,
$$\left\{
	\left(\left\lceil\frac{rt}{\lambda}\right\rceil+j
	\right)\bmod r:
	1\leq t\leq\lambda
	\right\} =\{(i+j)\bmod r:1\leq i\leq r\} =\{0,1,\ldots,r-1\}.$$
Since $r\geq3$, there exists an integer $t_0$
with $1\leq t_0\leq\lambda$ such that
$$
\left(\left\lceil\frac{rt_0}{\lambda}\right\rceil+j
\right)\bmod r=2.
$$
Hence,
$$\lambda p^{m-e}\sigma_2 =\sum_{t=1}^{\lambda}
	q^{\left(\left\lceil\frac{rt}{\lambda}\right\rceil+j
		\right)\bmod r} \geq q^{\left(\left\lceil\frac{rt_0}{\lambda}
		\right\rceil+j\right)\bmod r} =q^2,$$
which contradicts $\lambda p^{m-e}\sigma_2<q^2$.

\textbf{Case 2.} $\lambda<r$.

For any integers $t_1,t_2$ with
$1\leq t_1<t_2\leq\lambda$, since
$\frac{r}{\lambda}>1$, we have
\[
\frac{rt_2}{\lambda}
-\frac{rt_1}{\lambda}
=\frac{r(t_2-t_1)}{\lambda}
\geq\frac{r}{\lambda}>1.
\]
It follows that
\[
1\leq\left\lceil\frac{rt_1}{\lambda}\right\rceil
<\left\lceil\frac{rt_2}{\lambda}\right\rceil
\leq r.
\]
Thus,
\[
0<
\left\lceil\frac{rt_2}{\lambda}\right\rceil
-\left\lceil\frac{rt_1}{\lambda}\right\rceil
<r,
\]
which implies that
\[
\left\lceil\frac{rt_1}{\lambda}\right\rceil+j
\not\equiv
\left\lceil\frac{rt_2}{\lambda}\right\rceil+j
\pmod r.
\]
Therefore, the integers
\[
\left(\left\lceil\frac{rt}{\lambda}\right\rceil+j
\right)\bmod r,\qquad 1\leq t\leq\lambda,
\]
are pairwise distinct.

Since
\[
\left(\left\lceil\frac{rt}{\lambda}\right\rceil+j
\right)\bmod r\in\{0,1\}
\]
for all $1\leq t\leq\lambda$, we obtain
$1\leq\lambda\leq2$.

If $\lambda=1$, then
\[
\lambda p^{m-e}\sigma_2
=\sum_{t=1}^{\lambda}
q^{\left(\left\lceil\frac{rt}{\lambda}\right\rceil+j
	\right)\bmod r}
\in\{1,q\}.
\]
Since $m-e\geq1$, we have
$p\mid p^{m-e}\sigma_2$.
Hence,
\[
p^{m-e}\sigma_2=q,
\]
which implies that
\[
\sigma_2=\frac{q}{p^{m-e}}
=\frac{p^m}{p^{m-e}}=p^e,
\]
a contradiction to $\sigma_2<p^e$.

If $\lambda=2$, then the two exponents are distinct
and belong to $\{0,1\}$.
Thus,
$$\lambda p^{m-e}\sigma_2 =\sum_{t=1}^{2}
	q^{\left(\left\lceil\frac{rt}{2}\right\rceil+j
		\right)\bmod r} =q^0+q^1 =q+1.$$
Since $m-e\geq1$ and $q=p^m$, we have
\[
p\mid\lambda p^{m-e}\sigma_2
\quad\text{and}\quad
p\nmid(q+1),
\]
a contradiction.

Consequently, in both cases, we obtain a contradiction.
Therefore, by Lemma~\ref{lem:missing-elements}~(3),
we have
\[
\CL_{n}(z)=\sigma_2\geq p^e>I.
\]

\textbf{(3) $\CL_{n}(-z)\geq J$.}

Suppose $0\in C_{-z}$.
Then there exists a nonnegative integer $j$ such that
\[
-zq^j\equiv0\pmod n.
\]
Thus, $n\mid zq^j$.
Since $\gcd(q,n)=1$, we have $\gcd(q^j,n)=1$,
which implies that $n\mid z$.
This contradicts $1\leq z<n$.
Hence, $0\notin C_{-z}$.
It follows from Lemma~\ref{lem:missing-elements}~(3)
that
\[
\CL_{n}(-z)=\min C_{-z}\geq1=J.
\]

This completes the proof.
	\end{proof}
	
By Lemmas  \ref{lem:small}-\ref{lem:extreme}, the necessity  of Theorem \ref{main-theorem} follows. Together with the sufficiency proved above, this completes the proof of Theorem \ref{main-theorem}.

\section{Conclusion}\label{sec5}

In this paper, we have investigated $e$-Galois dually-BCH codes, namely narrow-sense BCH codes whose $e$-Galois dual codes are also BCH codes with respect to the same primitive $n$-th root of unity. Since the $e$-Galois inner product contains both the Euclidean and the Hermitian inner products as special cases, this notion provides a unified framework for studying the duals of BCH codes and for deriving lower bounds on their minimum distances by means of the BCH bound. The main contributions of this work are summarized as follows.

First, for the narrow-sense BCH code $\C_{(q,n,\delta,1)}$ of arbitrary length $n$ with $\gcd(n,q)=1$, we establish a necessary and sufficient condition for $\C_{(q,n,\delta,1)}$ to be an $e$-Galois dually-BCH code, stated entirely in terms of its defining set. Complementarily, we derive a further necessary and sufficient condition characterizing precisely when $\C_{(q,n,\delta,1)}$ fails to be an $e$-Galois dually-BCH code. Both criteria are independent of any special arithmetic form of the code length: they reduce the dually-BCH property to an explicit structural relation between the $q$-cyclotomic cosets contained in the defining set and those of the $e$-Galois dual, and thus can be applied directly to any prescribed length and designed distance. In particular, they provide a systematic way to decide whether the BCH bound can be invoked for the $e$-Galois dual code without determining its minimum distance directly, which is in general a hard problem.

Second, by applying these two criteria to narrow-sense BCH codes of length $n=\frac{q^{r}-1}{\lambda}$ with $\lambda\mid q-1,$ we obtain a necessary and sufficient condition in terms of the designed distance $\delta$ for such codes to be $e$-Galois dually-BCH codes. This yields a complete and easily checkable characterization for the practically important family of length $
n=\frac{q^{r}-1}{\lambda},$
which includes the primitive case $\lambda=1$ and the projective case $\lambda=q-1$. The result extends the work of Zhou et al. on primitive narrow-sense $e$-Galois dually-BCH codes from $\lambda=1$ to every divisor $\lambda$ of $q-1$, and resolves the research problem
posed by Fan, Li and Ding \cite{FanLD2023TIT} concerning the
characterization of projective narrow-sense BCH codes
over finite fields of square order $q\geq9$ being
Hermitian dually-BCH codes for $r\geq3$.

\end{document}